\documentclass[11pt,a4paper]{article}
\usepackage[utf8]{inputenc}
\usepackage[T1]{fontenc}
\usepackage{lmodern}
\usepackage[british]{babel}
\usepackage{amsmath, amsfonts, mathtools, amssymb, graphicx, float, xcolor,
            hyperref, authblk, framed, amsthm}
\hypersetup{hidelinks}
\usepackage[left=2.00cm, right=2.00cm, top=2.00cm, bottom=2.00cm]{geometry}

\usepackage{array}
\usepackage{booktabs}
\usepackage{cite}
\usepackage{tikz}
\usetikzlibrary{positioning,arrows.meta,fit,calc,decorations.pathreplacing}
\tikzset{
  tx/.style={draw, rounded corners=2pt, align=center, font=\tiny\ttfamily,
             minimum height=5.5mm, inner xsep=2.5pt, inner ysep=1.5pt},
  setupb/.style={tx, fill=green!18},
  al/.style={tx, fill=violet!18},
  bo/.style={tx, fill=magenta!13},
  txout/.style={tx, rounded corners=0pt, dashed, draw=black!55,
               fill=none},
  floatout/.style={txout, draw=orange!75!black},
  dead/.style={tx, fill=gray!8, draw=gray!60, text=gray!60},
  deadout/.style={txout, draw=gray!50, text=gray!55},
  lbl/.style={font=\tiny, inner sep=1pt, align=center},
  note/.style={font=\tiny, align=left},
  fl/.style={-{Stealth[length=3.5pt]}, thin},
  flx/.style={-{Stealth[length=3.5pt]}, thin, gray!55},
  bus/.style={gray!75, thin},
  ref/.style={-{Stealth[length=3.5pt]}, thin, dashed, gray!70}
}

\newcommand{\hopd}{arc (90:-90:0.1)}

\input{glyphtounicode}
\pdfglyphtounicode{Delta}{0394}

\newtheorem{rmk}{Remark}[section]
\newcommand{\bigO}{\mathcal{O}}

\newcommand{\txname}[1]{\texttt{#1}}
\newcommand{\ioname}[1]{\texttt{#1}}
\newcommand{\opc}[1]{\texttt{#1}}
\newcommand{\tuple}[1]{\(\langle\) #1 \(\rangle\)}

\title{Twin-Track Channels:\\Routable OTS-PC with Unconstrained Dispute
Windows\\and Survivable Data Loss}
\author[1,2]{Sergio Demian Lerner\thanks{\href{mailto:sergio@fairgate.io}{sergio@fairgate.io}}\hspace{3pt}}
\affil[1]{Fairgate Labs}
\affil[2]{Rootstock Labs}
\date{}

\begin{document}

\maketitle

\begin{abstract}
An OTS-PC channel \cite{otspc2025} proves fraud with a one-time signature
over a sequence number and a pre-signed punishment transaction. That
evidence is not a bearer secret, as it is in Poon-Dryja channels. The
punishment must therefore name an outpoint fixed at setup, and every satoshi
the punishment reaches must stay at that outpoint until the dispute is
settled. HTLC outputs are among those satoshi. An HTLC therefore cannot be
resolved until the dispute window has run, so that window is a term in the
channel's advertised \texttt{cltv\_expiry\_delta}.

We describe \emph{Twin-Track Channels}. The construction splits the channel
into two pots at setup. The \emph{flow} pot bounds what may be in flight.
The \emph{non-flow} pot carries the balances. The punishment is split to
match. The name refers to the two clocks rather than to the two pots: an
OTS-PC channel already holds value in flight, and what this construction
adds is a clock of its own for that value. The HTLC timeout is then
independent of the dispute timeout.

An owner who closes unilaterally publishes a transaction that asserts the
state they claim, and that assertion is where the one-time signature
appears. It has one output per pot, and each of those outputs is spent by a
chain of its own: the flow chain carries a short relative lock, the non-flow
chain the dispute window. The punishment proves staleness once and then
takes each pot in a transaction of its own. An HTLC output becomes spendable
a few blocks after the assertion rather than at the end of the dispute
window, so the forwarding budget does not depend on the dispute window.

Two subprotocols make the loss of an owner's state survivable. A
construction that punishes by confiscation cannot distinguish a thief from
an owner whose record of the state is wrong, and charges both the whole
deposit. Here the punishment settles the balances at the punisher's state
and moves a penalty across, so a silently rolled-back database costs its
owner a penalty and its share of the value in flight, rather than their
deposit.

The bound on that cost has a condition. A punishment pre-signed at any state
above the one asserted answers that assertion, so a punisher holding the
history chooses which of them to settle at. The cost carries three terms:
the penalty, the owner's share of the value in flight, and the distance the
balance moved across the states still open to that choice. The distance is
the term an implementation holds down, and an implementation that limits it
bounds the whole cost. An owner one state behind leaves one state's movement
to choose among, and an owner that has rolled back further leaves more.

An owner who has lost the state entirely can compel the counterparty to
publish it, pot by pot: a pot the counterparty leaves unsettled passes whole
to the owner.

A delegated watchtower defends a channel without learning what the channel
holds.
\end{abstract}

{
\setcounter{tocdepth}{2}
\setlength{\parskip}{0pt}
\small
\tableofcontents
}

\section{The problem}

A Lightning node that forwards a payment must learn the on-chain outcome of
its outgoing HTLC before its incoming HTLC expires. The margin it has is the
\texttt{cltv\_expiry\_delta} it advertises. In the Poon-Dryja construction
\cite{poon2016bitcoin} that margin is small. The HTLC output lives in the
commitment transaction and is publishable at once, so the node needs one
confirmation for the commitment transaction and one for the HTLC
transaction. A widely deployed implementation budgets 39 blocks for the
pair.

In an OTS-PC channel the same outcome is four confirmations away.
\txname{CommitExit}, \txname{AssertExitState}, \txname{FinalizeExit} and the
spend of the HTLC output must each confirm, and the dispute window $T$ sits
between \txname{AssertExitState} and \txname{FinalizeExit}. Write $c$ for
the blocks between a broadcast and its inclusion in a block, $g$ for the
grace period a node waits on an unresponsive peer, and $\rho$ for a
worst-case reorganisation depth. Section \ref{budget} derives, from BOLT 2's
model for a node between two channels \cite{bolts}, that the delta such a
channel must advertise is

$$\Delta \;=\; T \;+\; 5c \;+\; 2g \;+\; 3\rho.$$

The term that matters is $T$, and it enters with a coefficient of one: the
choice of dispute window is also a choice about routability. Take the
values BOLT 2 calls reasonable, $c=12$, $g=2$ and $\rho=2$, at which a node
between two conventional channels advertises 34. A window of $T=40$ blocks
makes an OTS-PC channel advertise 110 blocks, roughly three times the
conventional figure and still inside what implementations accept. A window
of one day, $T=144$, makes it advertise 214. A sender's budget is what that
spends: the default ceiling on a route's total delta is 1008 blocks in one
widely deployed implementation \cite{ldk_cltvbudget}, so a 214-block hop
consumes more than a fifth of a route and four of them exhaust it. An
operator may want a generous dispute window for resilience against
congestion, against an eclipse attempt, or against a watchtower that reacts
slowly. That operator pays for the window in routability, at one block per
block.

This paper asks whether the dispute window and the forwarding budget can be
decoupled.

Throughout, \emph{the base paper} means \cite{otspc2025}, the OTS-PC
construction that this variant modifies. \emph{The base construction} means
the design specified there.

\section{The source of the coupling}

\subsection{The pre-signing wall}

In OTS-PC the proof of fraud has two parts: a one-time signature over a
stale sequence number $j$, and evidence that a later state $i$ exists. The
evidence is a pre-signed transaction, \txname{PunishX($i$)}. The signature
in that transaction commits to the outpoints the transaction spends.

One such transaction covers every stale $j<i$. The script checks that $j$
is less than a constant $i$, and the punished funds sit at
\ioname{Initial\_Funds\_out}, an outpoint that \txname{Setup} creates and
that is therefore identical in every state. The owners and their
watchtowers need keep only the latest punishment, which is the $\bigO(1)$
storage claim.

This forces a rule on the rest of the construction.

\begin{rmk}[The pre-signing wall]
\label{wall}
Any value that the punishment must be able to seize has to remain at an
outpoint fixed by \txname{Setup} until the dispute is settled. Value that
moves to a per-state outpoint before then cannot be named by a punishment
signed in advance.
\end{rmk}

The Poon-Dryja construction has no such rule. Its proof of fraud is a
per-commitment revocation secret. A secret is self-validating and needs no
context, so a script may offer it as a spending path in any output,
including an HTLC output, with no timelock in front of it. The BOLT
specification uses that property. An HTLC may time out or be fulfilled
there while the penalty delay is still running
\cite{lightning_bolts_03_transactions}.

One one-time key per channel therefore buys constant storage at a price.
The price is the bearer proof of revocation, and with it the ability to
decouple HTLC resolution from the dispute window. Most of this paper pays
that price.

The same property also gives something back, and section \ref{bounded}
collects it. A punishment that must be a pre-signed transaction is a
punishment whose outputs the two parties choose. A bearer secret can only
be all or nothing.

\subsection{The two places in-flight capacity can be carved out}
\label{placement}

The capacity for value in flight can be carved out in two places: at
\txname{AssertExitState}, which an exiting owner builds at the state it
publishes, or at \txname{Setup}, whose outputs are fixed before the channel
opens. Remark \ref{wall} rules out the first and points at the second. The
construction of section \ref{construction} is shaped by that, so this
section is explicit about it.

\paragraph{Splitting the pot at \txname{AssertExitState}.}
The obvious move is to let \txname{AssertExitState($i$)} spend
\ioname{Initial\_Funds\_out} and emit two outputs. One output carries the
balances; the other carries the HTLCs. The HTLC outputs then exist early.

The punishment must spend the balances output. That output belongs to a
transaction built at state $j$, which is the state the cheater chose to
publish. A punishment signed at state $i$ cannot name an outpoint that the
counterparty creates afterwards. The owners therefore need a separate
punishment for every pair $(i,j)$, and must retain $\bigO(N)$ of them,
writing $N$ for the number of states the channel has reached. This
costs the exact property the construction exists to provide. The same
argument explains why the asymmetric-exit variant of the base paper also
loses $\bigO(1)$.

\paragraph{Splitting the pot at \txname{Setup}.}
The second move splits the pot where outpoints are fixed. \txname{Setup}
emits two funded outputs instead of one. \ioname{flow\_out} bounds what may
be in flight. \ioname{nonflow\_out} carries the balances. Pre-signed
transactions name both outputs in the ordinary way. The punishment is split
to match: one transaction per pot, each spending that pot's own
\txname{Setup} output.

We adopt the second move, because it is the one that leaves the wall
intact. The party being punished creates no input the punishment spends.
One pre-signed set per state therefore covers every stale $j<i$, and a
watchtower retains only the latest set.

\begin{rmk}
\label{whyots}
Abandoning the one-time signature is a third option, and this remark says
what it costs. Defending a pot with a revocation secret held by the victim
is the Poon-Dryja answer. It puts the punishment back on an outpoint the
cheater creates. The victim can still act, because the victim can derive
the key and sign on the spot. A watchtower cannot. A tower is kept blind so
that it holds nothing it could steal with, so it must be handed one
pre-signed response per state and must keep all of them.

The one-time signature places the staleness proof in a signature the
cheater publishes, rather than in a secret the victim keeps. That
placement lets the punishment live at a fixed outpoint. A variant that
abandons the one-time signature for part of the channel abandons the
reason for using OTS-PC on that part.
\end{rmk}

\section{The construction}
\label{construction}

\emph{Twin-Track Channels} names two tracks that reach the same destination
at different speeds, and the name claims nothing further. The base
construction keeps its own name, and \emph{OTS-PC} throughout this paper
denotes \cite{otspc2025} and not the construction presented here.

The two pots keep their names too: \ioname{flow\_out} and
\ioname{nonflow\_out} name the two halves of the channel, and section
\ref{ledger} says what each one holds and what an update moves. Every output
and every signature below them is organised around those two halves.
Renaming them after the construction that splits them would serve nothing.

\subsection{The ledger}
\label{ledger}

A state divides the channel into five quantities. Write $I_{BAL}$ for what
the channel holds and $F$ for the flow ceiling. The two owners are Alice
and Bob. The non-flow pot holds their balances, $A_{BAL}(i)$ for Alice and
$B_{BAL}(i)$ for Bob. The flow pot holds their idle shares, $\alpha(i)$ and
$\beta(i)$ in the same order, which are what each owner may put in flight,
and the principals $h_1,\dots,h_n$ of the HTLCs outstanding at $i$, summing
to $H(i)$. Setting fees aside, two sums hold at every state:

$$A_{BAL}(i) + B_{BAL}(i) = I_{BAL}-F, \qquad
  \alpha(i)+\beta(i)+H(i) = F.$$

Two sums and not one, because the pots are separate outputs settled by
separate transactions. Each total is fixed by the \txname{Setup} output
that holds it, and no update changes either. What an update changes is
the split inside each, and a single update may change both --- which is
what lets value be re-apportioned between an owner's fast money and its
slow money without anything crossing between the outputs.

\paragraph{An offer moves principal from the idle share into flight.} An HTLC has three events in its
life. One owner \emph{offers} it, putting its principal in flight, and the
HTLC is then either \emph{settled}, because the receiver produced the
preimage, or \emph{failed}, because nobody did. Offering takes the principal
from the offerer's idle share into flight: $\alpha$ falls by $h_k$ and $H$
rises by it. Failing returns it, and the flow pot is where the whole of that
happens.

\paragraph{A settlement is a failure in one pot and a transfer in the
other.} Settling returns the principal to the \emph{offerer's} idle
share, exactly as failing does, and moves the same amount from the
offerer's balance to the receiver's. For an HTLC of $h_k$ that Alice
offered and Bob claimed:
$$\alpha \;\mathrel{+}=\; h_k, \qquad
  A_{BAL} \;\mathrel{-}=\; h_k, \qquad
  B_{BAL} \;\mathrel{+}=\; h_k.$$
A settlement and a failure differ in the two balance terms and nowhere else.

Both sums of the display above hold, and \emph{nothing crosses between
the two outputs}. Each pot keeps the total its \txname{Setup} output fixed;
only the split inside it moves. That is what makes this an ordinary
state change rather than a transaction: two outputs are re-apportioned
at once, and neither is re-funded.

\paragraph{The offerer's capacity to send again.}
An owner's idle share no longer falls as it pays --- it returns at every
settlement --- so what bounds an owner's sending over the channel's life
is its balance and not the flow ceiling. $F$ bounds the amount in flight
at one moment, as a ceiling should, and bounds nothing else about
throughput.

Take $I_{BAL}=100$ and $F=5$, with Alice holding $95$ of the balance and
all $5$ of the idle flow. She pays five, and the five returns to her idle
share while her balance falls to $90$ and Bob's rises to $5$. She pays
five again. She can do that nineteen times, which is her balance, and
not once, which is the float.

\paragraph{Rebalancing the flow against the balances.} The same shape
serves in general, and not only at a settlement. Move $x$ of idle flow
from one owner to the other and $x$ of balance the other way, and every
owner's total is unchanged while the two splits are not. It is one state
change, so the two halves cannot come apart.

The choice of where to leave the unused flow is therefore free, and
nearly without consequence. One consequence remains, and it is the
reason to divide the unused flow evenly rather than to guess at the
traffic: the flow pot is the \emph{fast} pot. Section \ref{budget}
releases it $d_{\text{flow}}$ blocks after an assertion while the
balances wait out $T$, so an owner's idle share is the part of its money
that leaves quickly when a channel closes unilaterally. Splitting the
unused flow in half gives the two owners the same quantity of that.

A second consequence is smaller and follows from an update carrying one
change: an owner whose idle share is below the HTLC it wants to offer
must rebalance first, in an update of its own. An $F$ whose half covers
the largest HTLC an operator expects removes the case.

\paragraph{The cost, and the pot that pays it.} Settled value moves
from the fast pot to the slow one. A receiver's claim is worth the same
and comes out later --- after $T$ rather than after
$d_{\text{flow}}$ --- which is the division section \ref{p2} describes
and not a new cost.

The cost that is new falls on section \ref{bounded}. A split that moves is a
split a punisher can choose among: every bound above an asserted state
admits the same assertion. Write $D$ for how far that choice can move the
victim's balance, as section \ref{bounded} does. A moving split makes $D$
the width of a balance's own history, which may be most of it; a frozen
split would make it zero. A delegated tower is what closes that, and section
\ref{bounded} is therefore load-bearing rather than a refinement. Freezing the balances
would close it too, at the price of this section.

\paragraph{Both directions draw on one ceiling.} An aggregate $F$ needs
admission control that holds across the two directions at once, and the
ledger supplies it: each owner offers only from its own idle share, so
$\alpha+\beta+H=F$ survives simultaneous offers in opposite directions
without either owner consulting the other. A pair of per-direction caps
would not give that. BOLT 2's advertised maximum bounds what the
\emph{remote} peer may have outstanding \cite{bolts}, so two such caps
bound two quantities and not their sum. What a twin-track channel
advertises is its own idle share.

\paragraph{A ceiling is not a throughput.} $F$ bounds what may be in flight
at one moment. What a channel carries over a day is bounded instead by how
fast each payment resolves, because an idle share comes back only when the
HTLC it funded settles or fails. Two channels with the same $F$ carry very
different volumes if one resolves its payments in a second and the other
leaves them outstanding for an hour.

\paragraph{The five quantities at a cooperative close.} A
cooperative close requires an empty HTLC set. An HTLC in flight has no
cooperative resolution: one party learns a preimage later, and a close
agreed now would have to guess which. With $H(i)=0$ the idle shares are
unencumbered, so the close pays each owner $A_{BAL}(i)+\alpha(i)$ and
$B_{BAL}(i)+\beta(i)$ less the fee. Omitting the idle share would hand it
to the other owner as surplus.

\subsection{Setup, and what reaches the chain}
\label{setup}

Two transactions open a channel, \txname{CommitSetup} and \txname{Setup},
and a healthy channel broadcasts only \txname{CommitSetup}.

\txname{CommitSetup} is the funding transaction. The owners' wallets
contribute inputs and take change in the ordinary way. The transaction pays
the whole channel to a single output under the covenant key. On chain it is
an ordinary Taproot payment with some inputs, some change and one
recipient.

\txname{Setup} spends that output and makes the six outputs the graph is
built on. Two of the six hold the channel's value, one per pot. The other
four are \emph{roots}: each is the funding head of a pre-signed chain that
one party may run, and carries no channel value. Write $\epsilon$ for the
fee one transaction of such a chain pays, so a root heading four
transactions is funded with $4\epsilon$. The owners pre-sign \txname{Setup}
when the channel opens and then keep it.
Nothing broadcasts it while the channel is healthy, because nothing needs
it. A cooperative close spends \txname{CommitSetup}'s output directly and
pays one payout to each owner. \txname{Setup} reaches the chain only when
an owner exits unilaterally, which is also when the graph beneath it
becomes visible.

\paragraph{Keeping the six outputs off the chain.} The six outputs
identify a channel. Four of them carry $4\epsilon$ and are byte-identical,
two are large, and all six pay the same key. No ordinary use of Bitcoin
produces that shape. Broadcasting \txname{Setup} when the channel opens
would therefore make every channel identifiable on chain for as long as the
chain exists, whatever its owners wanted.

Spending \txname{CommitSetup}'s output reveals nothing by itself. It is a
key-path Taproot spend with no script. Only the layout of \txname{Setup}
identifies the channel, and putting that layout behind a transaction that
is usually never published hides it.

What a healthy channel leaves on chain is therefore two transactions that
look like payments:

\begin{center}\small
\begin{tabular}{lll}
\toprule
 & inputs & outputs \\
\midrule
\txname{CommitSetup} & the owners' wallet coins & the channel, and change \\
cooperative close & that one output & $A_{BAL}(i)$, $B_{BAL}(i)$ \\
\bottomrule
\end{tabular}
\end{center}

\paragraph{The arrangement leaves the pre-signing wall intact.} It does not cost the
pre-signing wall of remark \ref{wall}. \txname{Setup} carries no state. The
pots are fixed sums and the four roots are fixed $\epsilon$, so the owners
sign \txname{Setup} once and its txid is settled when the channel opens.
Its outputs are therefore as fixed as \txname{CommitSetup}'s outputs would
have been.

The party being punished does not create \txname{Setup} either. It is
covenant-signed, and either owner may broadcast it. By the time there is
anything to punish, the cheater has published it already, because the
cheater's own exit root is one of its outputs.

\paragraph{One extra confirmation, and a head that can stick.} One more confirmation in front of every
unilateral exit, which section \ref{budget} prices. And one transaction
that can be stuck at the head of the chain, which section \ref{open}
discusses.

\begin{rmk}
\label{announce}
The single funded output also makes a channel announceable. Section
\ref{gossip} gives the details. That output has exactly the shape the
proposed taproot gossip extension asks for, and exactly the shape the
deployed gossip protocol excludes.
\end{rmk}

\txname{Setup} splits the funded value in two and roots four chains.

$$I_{BAL} \;=\; \underbrace{(I_{BAL}-F)}_{\ioname{nonflow\_out}} \;+\;
  \underbrace{F}_{\ioname{flow\_out}}$$

$F$ is the flow pot: the greatest value that may be in flight at once. It
plays the part of Lightning's
\texttt{max\_}\allowbreak\texttt{htlc\_}\allowbreak\texttt{value\_}%
\allowbreak\texttt{in\_}\allowbreak\texttt{flight\_}\allowbreak\texttt{msat}
\cite{bolts}, and section \ref{p3} returns to how it should be sized. It is
not the Lightning \emph{channel reserve}: \texttt{channel\_}\allowbreak%
\texttt{reserve\_}\allowbreak\texttt{satoshis} is a floor each owner must
keep in their own balance as something to lose, which is the opposite sense.
An OTS-PC has no equivalent, and under the penalty of section \ref{bounded}
it needs none: the thing an owner has to lose is the penalty $P$, fixed at
setup rather than maintained in their balance.

Neither pot is subdivided between the owners at \txname{Setup}. Who is owed
what is carried by the state, and the transactions that distribute each pot
are pre-signed afresh at every update, as in the base paper.

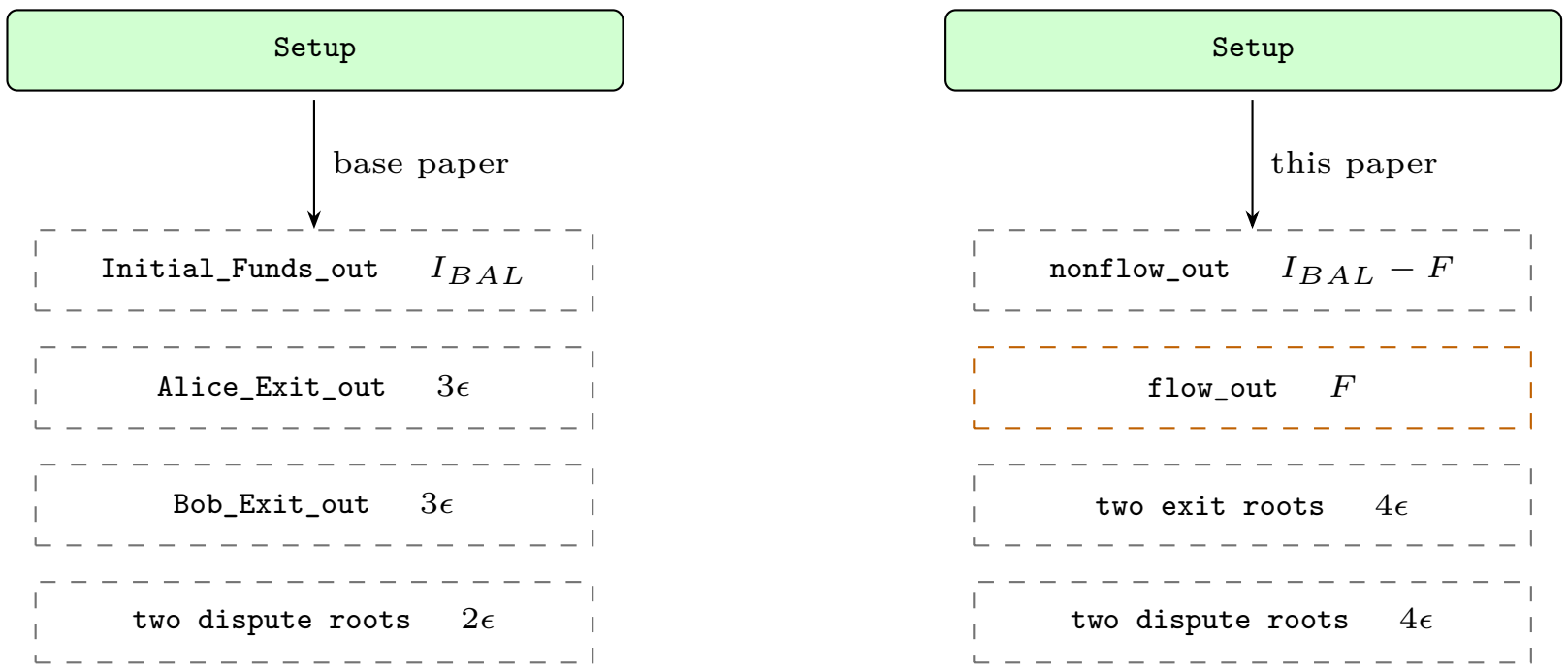
\begin{figure}[h]
\centering
\begin{tikzpicture}[x=1cm, y=1cm]
\node[setupb, minimum width=42mm, anchor=north west] (s1) at (0,0) {Setup};
\node[lbl, anchor=west] at (2.18,-1.06) {base paper};
\node[txout, anchor=north, minimum width=38mm] (a1) at (2.1,-1.5)
  {Initial\_Funds\_out \quad $I_{BAL}$};
\node[txout, anchor=north, minimum width=38mm] (a2) at (2.1,-2.3)
  {Alice\_Exit\_out \quad $3\epsilon$};
\node[txout, anchor=north, minimum width=38mm] (a3) at (2.1,-3.1)
  {Bob\_Exit\_out \quad $3\epsilon$};
\node[txout, anchor=north, minimum width=38mm] (a4) at (2.1,-3.9)
  {two dispute roots \quad $2\epsilon$};

\node[setupb, minimum width=42mm, anchor=north west] (s2) at (6.4,0) {Setup};
\node[lbl, anchor=west] at (8.58,-1.06) {this paper};
\node[txout, anchor=north, minimum width=38mm] (b1) at (8.5,-1.5)
  {nonflow\_out \quad $I_{BAL}-F$};
\node[floatout, anchor=north, minimum width=38mm] (b2) at (8.5,-2.3)
  {flow\_out \quad $F$};
\node[txout, anchor=north, minimum width=38mm] (b3) at (8.5,-3.1)
  {two exit roots \quad $4\epsilon$};
\node[txout, anchor=north, minimum width=38mm] (b4) at (8.5,-3.9)
  {two dispute roots \quad $4\epsilon$};

\draw[fl] (2.1,-0.62) -- (a1.north);
\draw[fl] (8.5,-0.62) -- (b1.north);

\node[note, anchor=north west, text width=120mm] at (0,-4.8)
  {The funded output is split in two; the total funded is unchanged. Both
   halves are fixed at \txname{Setup}, which is what lets the punishment name
   either of them with a signature made once per state.
   \txname{Setup} is itself spent out of one output of
   \txname{CommitSetup}, and a cooperative channel never broadcasts it
   (section \ref{setup}). The figure draws the shape of
   \txname{Setup} and not what a chain observer sees.
   The $\epsilon$ outputs grow because both chains below them fork: a root, a
   transaction that forks, and one child per pot, each paying one $\epsilon$.
   \ioname{flow\_out} is drawn in orange throughout this paper.};
\end{tikzpicture}
\caption{The outputs of \txname{Setup} in the base paper and in this
construction. A transaction is a rounded filled box and an output is a
dashed rectangle, following the convention of the base paper.}
\label{fig:setup}
\end{figure}

Two of the four roots are the owners' exit roots and two are their dispute
roots. Each carries $4\epsilon$, because the chain below it holds four
transactions over three levels: the root, a transaction that forks, and one
child per pot. Figure \ref{fig:setup} contrasts the layout with the base
paper's.

\txname{CommitSetup}'s single output carries all of it: the two pots, the
four roots, and one $\epsilon$ for \txname{Setup} itself.

\subsection{Announcing the channel}
\label{gossip}

What an announcement buys is \emph{discovery}. An unannounced channel is
absent from the network graph, so no sender finds it by searching. A
sender reaches it only by being told, which in the deployed protocol
means a BOLT 11 route hint \cite{bolts}.

A hint is not restricted to one hop. The \texttt{r} field carries one or
more ordered entries, so an unannounced channel may sit in the middle of
the hinted tail of a route, and an unannounced channel can forward. What
it cannot do is carry a payment whose sender was never told about it,
which is every payment except those addressed to a node that publishes
the hint. An announceable channel is a hop for the whole network; an
unannounced one is a hop for the payments its own endpoint arranges.

BOLT 7 binds an announcement to the chain. A
\texttt{channel\_}\allowbreak\texttt{announcement} names a
\texttt{short\_}\allowbreak\texttt{channel\_}\allowbreak\texttt{id}. A
verifier resolves that identifier to a funding output. The verifier accepts
the announcement only if the output's scriptPubKey is \emph{exactly}
$\textrm{p2wsh}(\textrm{2-of-2}(\texttt{bitcoin\_key\_1},
\texttt{bitcoin\_key\_2}))$ over the two declared keys \cite{bolts}.

That check is a script comparison and not a signature verification, and it
admits no exceptions. No SegWit v1 output can satisfy it. No Taproot-funded
channel can therefore be announced on the deployed network, whether it is
this construction or a Simple Taproot Channel.

\paragraph{The declaration the construction wants.} \txname{CommitSetup}
pays the whole channel to a key-path-only Taproot output over
$$P \;=\; \textrm{KeyAgg}(\textrm{KeySort}(K_A, K_B))$$
where $K_A$ and $K_B$ are the owners' covenant keys.

Within this subsection $P$ is BIP-341's internal key, written as that
standard writes it, and not the penalty of section \ref{bounded}. Three
output keys can be built from $P$, and they are different points.
The \emph{raw} form takes $P$ itself as the output key. The BIP-86 form takes $P$ tweaked for an empty script tree, $Q = P + t(P)G$
with $t(P) = \mathrm{H}_{\textrm{TapTweak}}(P)$ and $G$ the generator. The \emph{scripted} form
tweaks by a non-empty Merkle root, which this construction's funding output never does, because
it carries no script path.

This construction uses the BIP-86 form. It is what an ordinary
single-signature wallet produces, which is the point of section
\ref{setup}, and it is what the implementation's \texttt{p2tr}
constructor produces for an absent Merkle root. The distinction is not
cosmetic: a verifier that rebuilds the raw form and compares it against a
BIP-86 output finds a mismatch and rejects a correct announcement.

A verifier given $K_A$ and $K_B$ can rebuild that scriptPubKey and compare
it against the output the
\texttt{short\_}\allowbreak\texttt{channel\_}\allowbreak\texttt{id} names.
That is the proof BOLT 7 makes, and a cheaper one. It reads one key rather
than a revealed 2-of-2, and one output rather than a choice between two
pots. It keeps the anti-flooding property, because an announcement still
costs an unspent output nobody else controls.

\paragraph{The proposed extension asks for precisely this.} The taproot
gossip extension \cite{taprootgossip} replaces the script comparison with a
signature. It offers two verification paths, and the difference between
them matters here.

The first path is a BIP-340 signature under the 3-of-3 aggregate
$$\textrm{KeyAgg}(\textrm{KeySort}(\texttt{node\_id}_1, \texttt{node\_id}_2,
  \texttt{taproot\_output\_key})).$$
This path treats the output key as opaque. Producing the signature is
harder when the output key is itself an aggregate of the two owners' keys:
the two owners then need a nested MuSig2 protocol. The draft states that no
such protocol is specified, and declines to rely on one.

The second path is a 4-of-4,
$$\textrm{KeyAgg}(\textrm{KeySort}(\texttt{node\_id}_1, \texttt{node\_id}_2,
  \texttt{bitcoin\_key}_1, \texttt{bitcoin\_key}_2)),$$
with the funding output built either as
$\textrm{KeyAgg}(\textrm{KeySort}(\texttt{bitcoin\_key}_1,
\texttt{bitcoin\_key}_2))$ or as that key tweaked by a Merkle root.

That is the path this construction wants, and it declares the two covenant
keys as the two bitcoin keys. One thing the draft leaves open decides
whether a verifier accepts: its first form does not say whether the output
key is the raw aggregate or the aggregate under the empty-tree tweak, and
those differ. A construction using the BIP-86 form against a verifier
rebuilding the raw form is rejected, and the reverse also.

The compatibility claim is therefore conditional, in two ways. It is
conditional on that ambiguity resolving in favour of the empty-tree tweak,
or on the funding output being built raw instead --- a local choice, since
the tweak commits to nothing this output uses. And it is conditional on a
draft: the extension is an open pull request, last revised September 2026
\cite{taprootgossip}, and its text may move. What is not conditional is
the shape of the output, which is one key and no script path either way.

It also avoids the nested-MuSig2 gap. A channel reaches that gap only by
declaring the aggregate in place of its two parts. Simple Taproot Channels
carry a Merkle root, and declare it: \texttt{merkle\_root\_hash} is the
serialised internal key there. This construction declares no Merkle root,
because its funding output has no script path --- which excludes the
scripted form, leaving the raw and empty-tree forms as the only candidates.

\paragraph{Announced channels use the deployed rule until the extension lands.} Fund an
announced channel into the P2WSH 2-of-2 that the deployed rule demands, and
leave unannounced channels on the covenant output. The rest of the graph is
unaffected. Exactly one input in the construction spends
\txname{CommitSetup}'s output: \txname{Setup}'s input, or a cooperative
close's. Only the witness on that input differs. It is either the covenant
key path or the two signatures the 2-of-2 script requires.

The choice does not affect the privacy argument of section \ref{setup},
because that argument does not apply to an announced channel. Such a
channel has published its funding outpoint to the whole network
deliberately, so a revealed 2-of-2 discloses nothing further. Section
\ref{setup} protects the channel nobody is told about, and that channel
keeps the Taproot output.

A network that adopts the extension can put announced channels back on the
covenant output. Channels already open keep working until they close,
because an accepted announcement does not depend on the extension. No
migration is required.

\subsection{The graph}
\label{path}

Alice's chains are given; Bob's are the mirror image. Let $H(i)$ be the total
value in flight at state $i$, with $H(i)\leq F$ enforced by both owners when
they agree to the state.

\begin{center}\small
\begin{tabular}{lll}
\toprule
transaction & inputs & outputs \\
\midrule
\multicolumn{3}{l}{\emph{opening, and only \txname{CommitSetup} is broadcast}}\\
\txname{CommitSetup} & the owners' wallet coins &
  \ioname{funded\_out}, change \\
\txname{Setup} & \ioname{funded\_out} & the six below \\
\midrule
\multicolumn{3}{l}{\emph{the exit}}\\
\txname{AliceCommitExit($i$)} & \ioname{Alice\_Exit\_out} &
  \ioname{AliceCommitExit\_out} \\
\txname{AliceAssertExitState($i$)} & \ioname{AliceCommitExit\_out} &
  \ioname{next\_flow}$^\dagger$, \ioname{next\_nonflow}$^\dagger$ \\
\txname{AliceDistributeFlow($i$)}$^\dagger$ & \ioname{next\_flow},
  \ioname{flow\_out} & \ioname{HTLC}$_1(i)\dots$\ioname{HTLC}$_n(i)$, \\
 & & the idle flow, to its owners \\
\txname{AliceDistributeNonFlow($i$)}$^\dagger$ & \ioname{next\_nonflow},
  \ioname{nonflow\_out} & $A_{BAL}(i)$, $B_{BAL}(i)$ \\
\midrule
\multicolumn{3}{l}{\emph{the punishment of Alice}}\\
\txname{CommitPunishAlice($i$)} & \ioname{Bob\_Disputes\_out} &
  \ioname{PunishAlice\_out($i$)} \\
\txname{PunishAliceWithOtsSig($i$)}$^\dagger$ &
  \ioname{PunishAlice\_out($i$)} & \ioname{for\_flow}, \ioname{for\_nonflow} \\
\txname{PunishAliceFlow($i$)}$^\dagger$ & \ioname{for\_flow},
  \ioname{flow\_out} & $F$ to Bob \\
\txname{PunishAliceNonFlow($i$)}$^\dagger$ & \ioname{for\_nonflow},
  \ioname{nonflow\_out} & $A_{BAL}(i)-P$, $B_{BAL}(i)+P$ \\
\bottomrule
\end{tabular}
\end{center}

$\dagger$ marks what differs from the base paper, and it is one idea applied
twice: each of the two chains forks into one branch per pot. Figure
\ref{fig:graph} is the whole of it.

The non-flow punishment is the one place where the base paper would have
written \emph{the pot, to the punisher}. It settles the balances at the
punisher's state and moves a penalty $P$ across instead; section
\ref{bounded} is why, and sizes $P$.

\paragraph{The two branches carry different locks.} The two locks are what
separate the two tracks. $\opc{CSEQV}(d_{\text{flow}})$ guards
\ioname{next\_flow}, with $d_{\text{flow}}$ small, and $\opc{CSEQV}(T)$
guards \ioname{next\_nonflow}, with $T$ the dispute window. An owner may therefore distribute the flow a few
blocks past the assertion, while the balances wait out the dispute
window.

\paragraph{Each pot is contested by exactly two transactions.}
\ioname{flow\_out} by \txname{AliceDistributeFlow($i$)} and
\txname{PunishAliceFlow($i$)}; \ioname{nonflow\_out} by the other pair.
Whichever confirms first wins, and the two contests are independent: neither
punishment is an input of the other, so losing one race does not block the
other. That is what makes it worth splitting the punishment rather than
taking both pots in a single transaction, which a lost race on either pot
would kill entirely.

\paragraph{Both owners contend for the same pots.} Alice's and Bob's
\txname{DistributeFlow} both spend \ioname{flow\_out}, so exactly one set of
HTLC outputs is ever created for a state. This is the same argument the base
paper relies on when it lets the two \txname{FinalizeExit} transactions
conflict on \ioname{Initial\_Funds\_out}; moving the HTLCs earlier keeps the
property only because something still conflicts.

\paragraph{The assertion spends neither pot.} It only reveals the one-time
signature and dates the two branches. Two consequences follow, and both are
simplifications the base paper's signature exchange needs no change to
accommodate. Both owners' assertions can confirm, so no path dies at its
assertion and nobody is left holding a chain they cannot finish. And both
distributions descend from the same assertion, so the two pots cannot be
settled at different states, and the amounts in one need no reconciliation
against the amounts in the other.

\paragraph{Fees.} Each root carries $4\epsilon$ and each transaction pays
one: the root's child takes $4\epsilon$ and leaves $3\epsilon$, the
forking transaction keeps one and gives one to each branch, and each child
pays its own. The pots themselves are untouched by this, apart from the
$\epsilon$ each distribution and each punishment pays out of the pot it
takes.

\begin{figure}[h]
\centering
\begin{tikzpicture}[x=1cm, y=1cm]
\node[setupb, minimum width=118mm, anchor=north west] (su) at (-0.4,0) {Setup};

\node[txout, anchor=north] (aex) at (1.3,-1.3) {Alice\_Exit\_out\\$4\epsilon$};
\node[floatout, anchor=north] (flo) at (5.0,-1.3) {flow\_out\\$F$};
\node[txout, anchor=north] (nfl) at (7.3,-1.3) {nonflow\_out\\$I_{BAL}-F$};
\node[txout, anchor=north] (dis) at (10.4,-1.3) {Bob\_Disputes\_out\\$4\epsilon$};

\node[al, anchor=north] (co)  at (1.3,-2.7) {AliceCommitExit($i$)};
\node[al, anchor=north] (as)  at (1.3,-4.1) {AliceAssertExitState($i$)};
\node[al, anchor=north] (df)  at (0.5,-6.1) {AliceDistributeFlow($i$)};
\node[al, anchor=north] (dnf) at (3.3,-7.6) {AliceDistributeNonFlow($i$)};

\node[bo, anchor=north] (pc)  at (10.4,-2.7) {CommitPunishAlice($i$)};
\node[bo, anchor=north] (po)  at (10.4,-4.1) {PunishAliceWithOtsSig($i$)};
\node[bo, anchor=north] (pf)  at (9.0,-6.1) {PunishAliceFlow($i$)};
\node[bo, anchor=north] (pnf) at (11.6,-7.6) {PunishAliceNonFlow($i$)};

\node[floatout, anchor=north, align=center] (hto) at (0.5,-9.05)
  {HTLC$_1(i)$ .. HTLC$_n(i)$\\and the idle flow};
\node[txout, anchor=north] (bal) at (3.3,-9.05) {$A_{BAL}(i)$, $B_{BAL}(i)$};

\coordinate (fbus) at (5.0,0 |- df.east);
\coordinate (nbus) at (7.3,0 |- dnf.east);
\coordinate (nhop) at (7.3,0 |- df.east);
\coordinate (thop) at (3.3,0 |- df.east);

\draw[fl] (1.3,-0.62)  -- (aex.north);
\draw[fl] (5.0,-0.62)  -- (flo.north);
\draw[fl] (7.3,-0.62)  -- (nfl.north);
\draw[fl] (10.4,-0.62) -- (dis.north);

\draw[fl] (aex.south) -- (co.north);
\draw[fl] (co.south)  -- (as.north);
\draw[fl] (0.5,-4.65) -- (df.north);
\draw[fl] (2.1,-4.65) -- (2.1,-5.05) -- (3.3,-5.05)
          -- ([yshift=1mm]thop) \hopd -- (dnf.north);
\node[lbl, anchor=east, text=orange!65!black] at (0.4,-5.3) {$\opc{CSEQV}(d_{\text{flow}})$};
\node[lbl, anchor=west, text=gray!60] at (3.4,-5.55) {$\opc{CSEQV}(T)$};

\draw[fl] (dis.south) -- (pc.north);
\draw[fl] (pc.south)  -- (po.north);
\draw[fl] (9.0,-4.65)  -- (pf.north);
\draw[fl] (11.6,-4.65) -- (pnf.north);
\node[lbl, anchor=west, text=gray!55, align=left] at (10.6,-3.55)
  {needs Alice's one-time\\signature over some $j<i$};

\draw[bus] (flo.south) -- (fbus);
\draw[fl]  (fbus) -- (df.east);
\draw[fl]  (fbus) -- (pf.west);
\draw[bus] (nfl.south) -- ([yshift=1mm]nhop) \hopd -- (nbus);
\draw[fl]  (nbus) -- (dnf.east);
\draw[fl]  (nbus) -- (pnf.west);

\draw[fl] (df.south)  -- (hto.north);
\draw[fl] (dnf.south) -- (bal.north);

\node[lbl, anchor=north, text=orange!65!black] at (6.2,-6.45)
  {one of the two wins};
\node[lbl, anchor=south, text=gray!55] at (6.0,-7.77) {one of the two wins};

\node[note, anchor=north west, text width=124mm] at (-0.4,-9.95)
  {Every input the punishment spends is created either by \txname{Setup} or
   by the punishment itself. One pre-signed set per state therefore covers
   every stale $j<i$, and a watchtower retains only the latest. This is the
   property the one-time signature provides and remark \ref{whyots} says a
   revocation secret would cost.
   The assertion spends neither pot: it reveals the one-time signature and
   dates the two branches, nothing more. Both owners' chains are built this
   way, and their \txname{DistributeFlow} transactions conflict on
   \ioname{flow\_out}, so the HTLC outputs of a state are created once.};
\end{tikzpicture}
\caption{Alice's exit and the punishment of Alice, with the two pots they
contest. The flow leaves after $d_{\text{flow}}$; the balances wait out
$T$.}
\label{fig:graph}
\end{figure}

\subsection{The outputs}
\label{outputs}

The table of section \ref{path} says which transaction creates which
output. This section says what each output is. The construction's claims
are claims about these scripts, and the rest of the paper refers to the
scripts by name.

Throughout, $X$ is whichever owner is acting and $\bar X$ is the other. A
statement about \txname{XCommitExit} is therefore a statement about both
owners' transactions.

The script notation is the base paper's Appendix A. \opc{Covenant-Check} is
the covenant's demand that both owners authorise the spend, which two
constructions meet; they are set out after the table.
\opc{OT-CSIGV}$(K)$ verifies a one-time signature.
\opc{CVALV}$(i)$ demands that the signed value be exactly $i$.
\opc{CHASHV}, \opc{CSEQV}, \opc{CLTV} and \opc{CSIG} are the hash, relative
lock, absolute lock and signature checks. \opc{CSIZEV}$(n)$ demands a
witness of exactly $n$ bytes and leaves it on the stack:
\opc{OP\_SIZE}, the constant, \opc{OP\_EQUALVERIFY}. \opc{CSHA256V}$(x)$
consumes a witness and demands $\mathrm{SHA256}$ of it to equal $x$:
\opc{OP\_SHA256}, the constant, \opc{OP\_EQUALVERIFY}. Section
\ref{htlc} says why an HTLC claim needs both. Every leaf is written in the order
it executes, with the signature check last and in the terminal \opc{CSIG}
form; section \ref{htlc} says why that is not cosmetic.

\begin{center}\small
\begin{tabular}{ll>{\raggedright\arraybackslash}p{58mm}}
\toprule
output & created by & leaves \\
\midrule
\ioname{flow\_out}, \ioname{nonflow\_out} & \txname{Setup} &
  \opc{Covenant-Check} alone \\
the exit and dispute roots & \txname{Setup} &
  \opc{Covenant-Check} alone \\
\midrule
\ioname{XCommitExit\_out} & \txname{XCommitExit($i$)} &
  \opc{OT-CSIGV}$(K_X)$ \opc{CVALV}$(i)$ \opc{Covenant-Check} \\
\ioname{next\_flow} & \txname{XAssertExitState($i$)} &
  1: \opc{CSEQV}$(d_{\text{flow}})$ \opc{Covenant-Check} \newline
  2$^\star$: \opc{CHASHV}$(h_{Y_X}(i))$ \opc{CSIG}$(K^{\bar X})$ \\
\ioname{next\_nonflow} & \txname{XAssertExitState($i$)} &
  1: \opc{CSEQV}$(T)$ \opc{Covenant-Check} \newline
  2: \opc{CHASHV}$(H_a)$ \opc{CHASHV}$(H_b)$ \opc{Covenant-Check} \newline
  3$^\star$: \opc{CHASHV}$(h_{Y_X}(i))$ \opc{CSIG}$(K^{\bar X})$ \\
\ioname{HTLC}$_k(i)$ & \txname{XDistributeFlow($i$)} &
  section \ref{htlc} \\
\midrule
\ioname{PunishX\_out($i$)} & \txname{CommitPunishX($i$)} &
  \opc{OT-CSIGV}$(K_X)$ \tuple{$i$} \opc{LESSTHAN} \opc{VERIFY}
  \opc{Covenant-Check} \\
\ioname{for\_flow}, \ioname{for\_nonflow} &
  \txname{PunishXWithOtsSig($i$)} &
  \opc{CSIG}$(K^{\bar X})$, the punisher's own, on the key path \\
\bottomrule
\end{tabular}
\end{center}

$\star$ marks the optional shortcut of section \ref{shortcut}, present only
in a channel that carries revocation secrets. Write $Y_X(i)$ for the per-state secret that shortcut uses; section
\ref{shortcut} derives it.

\opc{OT-CSIGV} is written here as the base paper writes it, as a fragment
leaving the signed value where \opc{CVALV} and \opc{LESSTHAN} can reach it.
That abstraction is right for the argument, and it is not what a real
Winternitz verifier does. Section \ref{wots} describes the verifier, prices
the two checks against it, and shows that one of the two needs no
comparison at all.

\paragraph{The two realisations of \opc{Covenant-Check}.}
\label{covenantshapes}
Every spend carrying \opc{Covenant-Check} requires both owners, and two
constructions impose that requirement.

The \emph{aggregate} realisation pays
$\textrm{KeyAgg}(\textrm{KeySort}(K_A, K_B))$ and carries no script tree.
Its witness is one BIP-340 signature on the key path. Producing that
signature takes a two-round protocol between the owners, in which each
commits to a nonce before seeing the other's.

The \emph{script} realisation carries one leaf,
\opc{CSIGV}$(K_A)$ \opc{CSIG}$(K_B)$, where \opc{CSIGV} is the
\opc{VERIFY} form of \opc{CSIG}. Its witness is the two owners'
signatures with that leaf and its control block. Each owner signs alone,
at any time, in either order.

A channel chooses between them when it opens, and the choice binds every
covenant output below \txname{Setup} for the life of the channel.

Both require the same two keys to consent, so every claim this paper
makes about what a covenant output permits holds under either. No
transaction of the graph reaches the chain unless both owners have
authorised exactly it.

\paragraph{The parties that may hold a covenant authorisation.} Consent is not the
whole requirement. An owner against whom a punishment is pre-signed
must not be able to produce that punishment's covenant authorisation,
and section \ref{p2}'s bound rests on it: \txname{CommitPunishX($i$)}
spends a \txname{Setup} output that exists once per owner rather than
once per state, so an owner able to publish it chooses a bound of
their own and leaves the punisher with no output to spend. The
punishment is then unavailable at every bound above the one chosen,
and an exit stale by any amount goes unanswered.

Neither realisation gives this for nothing. Under the script
realisation it follows from each owner signing alone: an owner signs
its half of the chain against itself and sends it, and never receives
the other half, so it holds one signature of the two. Under the
aggregate realisation the signing protocol must arrange the same
asymmetry, which MuSig2 permits --- partial signatures are exchanged
per message, and an owner that is not sent the counterparty's partial
for a message cannot form that message's signature. A protocol that
combined every message for both owners would satisfy consent and
break this.

They differ in weight. The script realisation puts two signatures, a leaf
and a control block where the aggregate puts one signature, and on the
heaviest transaction of the graph that difference is
%
%
265 weight units. That transaction is $w_{0}$ of section
\ref{htlccount}. The same weight would otherwise buy HTLC outputs, and
265 units buys one and a half of them.

They differ in rounds, and that is what the weight buys. An owner holding
the script realisation signs as soon as it has the message: no nonce to
commit, none to keep, and none that two signatures could share. Remark
\ref{presign} is where the difference reaches the protocol.

They do not differ in what a spend discloses. A script path reveals its
leaf, and the outputs the choice binds all lie below \txname{Setup},
which reaches the chain only when an owner exits unilaterally --- the
case section \ref{setup}'s privacy argument excludes, because the layout
of \txname{Setup} identifies the channel on its own.

\paragraph{\texttt{nSequence} and version 2 under a pre-signed spend.} A leaf's \opc{CSEQV} is only
half of a relative lock. Consensus enforces it only when the spending
input's \texttt{nSequence} encodes a delay at least as large and the
spending transaction's version is 2 \cite{bip68}. Neither condition is
visible in the leaf, and a transaction that omits either spends the output
immediately with the leaf satisfied.

Every spend of a locked leaf in this construction is pre-signed, so both
conditions are fixed when the channel opens and cannot be changed
afterwards without invalidating the signature that authorises the spend.
That is what makes a lock written in a leaf a lock a party must actually
wait out. Concretely, and taking the lock names from the leaf table above
and from sections \ref{wt} and \ref{quit}:

\begin{center}\small
\begin{tabular}{lll}
\toprule
transaction & input & \texttt{nSequence} \\
\midrule
\txname{XDistributeFlow($i$)} & \ioname{next\_flow} & $d_{\text{flow}}$ \\
\txname{XDistributeNonFlow($i$)} & \ioname{next\_nonflow} & $T$ \\
\txname{WTX-CommitPunishY($i$)} & \ioname{WTX\_Disputes\_out} & $w$ \\
\txname{AliceQuitsFlow} & \ioname{quit\_flow\_out} & $Q$ \\
\txname{AliceQuitsNonFlow} & \ioname{quit\_nonflow\_out} & $Q$ \\
\bottomrule
\end{tabular}
\end{center}

\ioname{for\_flow} and \ioname{for\_nonflow} carry no relative lock,
and neither does \txname{CommitPunishX($i$)}: a punishment waits for
nothing once the assertion it answers is on chain. The one lock in a
dispute is $w$ on the tower's root, which is the difference between the
owner's dispute root and the tower's, and section \ref{wt} is why. All transactions in the graph are version 2,
including those with no lock to enforce, so that no builder can be the one
that forgets.

Four of these outputs carry the weight of the construction, and the
paragraphs below describe them.

\paragraph{\ioname{XCommitExit\_out}.} The leaf demands a one-time signature
over exactly $i$, so publishing \txname{XAssertExitState($i$)} puts that
signature in a witness on chain whether its publisher wants it there or not.
That is the whole mechanism: the staleness proof is produced by the party
being proved stale.

\paragraph{\ioname{PunishX\_out($i$)}.} The mirror image. Its leaf demands a
one-time signature over anything \emph{below} $i$, so an owner who asserts a
stale $j$ supplies exactly what it wants. One such output covers every $j<i$
at once. A watchtower therefore keeps one set per state rather than one set
per pair of states. \txname{CommitPunishX($i$)} creates the output out of a
\txname{Setup} output, and the party being punished never creates it.

The origin of $i$ is a requirement and not a detail. The leaf accepts any
signature below the bound. Suppose a punisher could create this output
alone. That punisher would choose the largest number the range allows and
would wait for the counterparty's \emph{honest} assertion. The assertion
puts a one-time signature on chain, and the punisher would use it to
punish an exit that was never stale.

\txname{CommitPunishX($i$)} spends a covenant output, which prevents this.
The party to be punished must co-sign that transaction, and will co-sign it
only for an $i$ both owners have agreed. The covenant there protects the
bound and not the payout. The payout belongs to the punisher by right once
the other owner has cheated.

\paragraph{\ioname{for\_flow} and \ioname{for\_nonflow}.}
\label{forflow}
Every other output here requires both owners to spend it. These two go to
the punisher alone. The argument for that is about incentive and not about
impossibility. Each output carries $\epsilon$ and authorises taking a pot.
A punisher who spent one in some other transaction would gain $\epsilon$
and would destroy their own claim on a pot worth far more.

The argument covers the money and would not reach a relative lock, which
a lone key path leaves to the punisher's discretion: the lock lives in
the spending transaction's sequence field, and a punisher holding the
only key that spend needs can sign it again without one. These two
outputs therefore carry no lock, and nothing in the construction asks
them to.

The saving is two signatures out of the two dozen a state update makes.
Those two signatures matter less for round trips, since the signings batch,
than for the count of one-time signing nonces. No nonce may ever be reused.

The cost is a safety rail rather than a defence. An output requiring both
owners cannot be swept by one owner's careless software, and these two
outputs can be. Such an accident would cost the punishment of one pot and
$\epsilon$.

\begin{rmk}
Making these two outputs covenant outputs as well is equally sound, and it
states a simpler rule: every output in the punishment chain, without
exception. That form costs two signatures and removes the need for the
argument above. We describe the cheaper form, because the argument is
short and the nonce count is what constrains a state update. An implementation that prefers one
rule to one rule with an exception loses nothing by choosing it.
\end{rmk}

\paragraph{\ioname{next\_nonflow}'s leaf 2.} This is the fast path of the
base paper's §2.7. Given both owners' timeout preimages, the balances skip
the dispute window entirely.

The leaf is safe only on the latest state. Taking it on a stale state would
skip the window the punishment needs. Nothing in the script enforces that
restriction, because it is a condition on when an owner may use a leaf they
hold and not on whether the leaf exists.

\subsection{The HTLC output}
\label{htlc}

An HTLC output carries two leaves, as in the base paper, with one
addition. Writing $R$ for the payment hash preimage, $T_k$ for the absolute
expiry and $d_{\text{refund}}$ for the relative delay this section adds:

\begin{center}
\begin{tabular}{ll}
\toprule
leaf & condition \\
\midrule
claim  & $\opc{CSIZEV}(32)$ $\opc{CSHA256V}(H_R)$
  $\opc{CSIG}(K_{\text{receiver}})$ \\
refund & $\opc{CLTV}(T_k)$ $\opc{CSEQV}(d_{\text{refund}})^\dagger$
  $\opc{CSIG}(K_{\text{sender}})$ \\
\bottomrule
\end{tabular}
\end{center}

$\dagger$ marks the addition. The relative lock defends the holder of the
preimage, and section \ref{stale} describes the attack it stops. The claim
leaf carries no timelock of any kind, and that absence is what lets the
holder claim as soon as the output appears.

Both leaves run in the order they are written, and each ends with the
signature check in the terminal \opc{CSIG} form. The base paper's appendix
uses that convention, and the convention is not cosmetic. Every other
condition here consumes its operands and pushes nothing. A leaf that ended
with one of those conditions would terminate with an empty stack, and it
would guard an output nobody could spend. Every leaf in the graph of
section \ref{path} follows the same rule.

\paragraph{The claim leaf commits to a Lightning preimage, and to its
length.} $H_R$ is the payment hash itself, $\mathrm{SHA256}(R)$, and
\opc{CSHA256V} compares against it directly. $\opc{CSIZEV}(32)$ runs
first and admits only a witness of exactly 32 bytes. Both conditions push
nothing beyond what they consume, so the leaf keeps the terminal
\opc{CSIG} form of the paragraph above: \opc{CSIZEV} leaves the witness in place for \opc{CSHA256V} to
consume.

The length is a condition of the protocol and not a detail of encoding.
BOLT 2 carries a \emph{fixed} 32-byte \texttt{payment\_preimage} in
\texttt{update\_}\allowbreak\texttt{fulfill\_}\allowbreak\texttt{htlc},
and BOLT 3's own HTLC-success path tests the length before consuming the
preimage \cite{bolts}. A leaf that tested only a digest would admit a
witness of any length whose digest matched, and a payee free to choose the
preimage can choose one of another length. The claim would confirm on
chain, the forwarder would learn a value it could not place in the message
its incoming channel requires, and it would have paid downstream with
nothing to collect upstream. No hash collision is involved: the payee
picks the preimage, and the hash in an invoice does not disclose its
length.

Verifying \opc{SHA256} rather than \opc{HASH160} follows from the same
requirement. A 160-bit digest of the payment hash would serve as a proxy
for it, and the construction defines a new script anyway, so it commits to
the twelve further bytes and states exactly the condition the incoming leg
and the wire protocol impose. What an accepted claim reveals is then a
preimage that is usable upstream by construction.

\paragraph{The number of HTLCs a state may carry.}
\label{htlccount}
The owners agree a maximum HTLC count $C$ when the channel opens, and
$\epsilon$ is sized against it. Each HTLC in flight is an output of
\txname{DistributeFlow}, so $C$ fixes the weight of that transaction, and
$\epsilon$ is the only fee it will ever pay: the allocation at
\txname{Setup} is made once, and neither owner can add to it from
outside. The requirement is
%
%
%
$$\epsilon \;\ge\; \big(w_{0} + C\,w_{h}\big)\,\phi,$$
where $w_{0}$ is the weight of the heaviest transaction of the graph with
nothing in flight, $w_{h}$ the weight one HTLC output adds, and $\phi$ the
feerate the graph is signed for. In the implementation $w_{h}$ is 172
weight units, which is a Taproot output, and $\phi$ is 250 satoshi per
thousand weight units. An $\epsilon$ of 1,000 satoshi then carries
thirteen HTLCs against the equality predicate of section \ref{wots} and
ten against the ordering predicate: the two verifiers differ by some 573
weight units, and that weight competes with the HTLC outputs for the same
fixed fee.

A count bounded by the flow pot alone would leave the weight of a
transaction both owners have already signed to whichever of them offers
HTLCs nearest the dust threshold. \txname{DistributeFlow} sits on the
flow branch, which races $d_{\text{flow}}$ (section \ref{race}), so a
distribution whose fixed fee falls short of the feerate the graph was
signed for is one that an honest owner cannot publish and a cheater's
can outrun.

$C$ is therefore a price and not a preference. Concurrency is paid for in
capital immobilised at a \ioname{Setup} output for the life of the
channel, where BOLT 2's \texttt{max\_accepted\_htlcs} bounds behaviour at
483 and immobilises nothing \cite{bolts}.

\paragraph{An HTLC too small to pay for its own output.} An output below
the dust threshold makes the whole transaction non-standard, so a single
small HTLC would stop \txname{DistributeFlow} relaying and cost the whole
flow branch rather than itself. The construction therefore does what
Lightning does: an HTLC whose value is below the threshold for its own
scriptPubKey gets no output, and its value becomes fee
\cite{lightning_bolts_03_transactions}.

Refusing such an HTLC when it is offered costs the same thing one step
earlier, because a peer that offers one then has no way to proceed.

The conservation rule of section \ref{ledger} is unaffected. A trimmed
HTLC counts in $H(i)$ on the off-chain ledger whether it reaches an
output or not, so \txname{DistributeFlow}'s inputs equal the pot either
way. The difference between its inputs and its outputs is larger by the
trimmed value, and that difference is fee. The same rule applies to an idle share $\alpha$ or $\beta$ below
the threshold.

The cost, stated plainly: whichever party would have won a trimmed HTLC
loses its value, and neither party knows in advance which of them that
will be, because that is decided by a preimage not yet revealed. An
extreme case follows --- a distribution in which every HTLC is trimmed
pays out nothing but the two idle shares, and the flow pot's entire
in-flight value goes to the miner. The amount at risk is bounded by the
dust threshold times the negotiated maximum HTLC count, both of which the
owners agree when the channel opens. It is the same bargain Lightning
makes.

\subsection{The race the flow branch creates}
\label{race}

A short flow branch creates a race. One parameter governs it,
$d_{\text{flow}}$. This section lays the race out, because
$d_{\text{flow}}$ is what the construction pays in place of the dispute
window, and a different kind of argument sizes it.

A cheater asserts a stale state $j$. The assertion reveals their one-time
signature over $j$, which is the proof the punishment needs. The victim
must then confirm \txname{PunishWithOtsSig} and \txname{PunishFlow} before
the cheater's \txname{DistributeFlow}, which becomes publishable
$d_{\text{flow}}$ blocks after the assertion.

\txname{CommitPunish} does not count against $d_{\text{flow}}$. The dispute root is
spendable from the moment the channel opens, so the victim can confirm
\txname{CommitPunish} in advance.

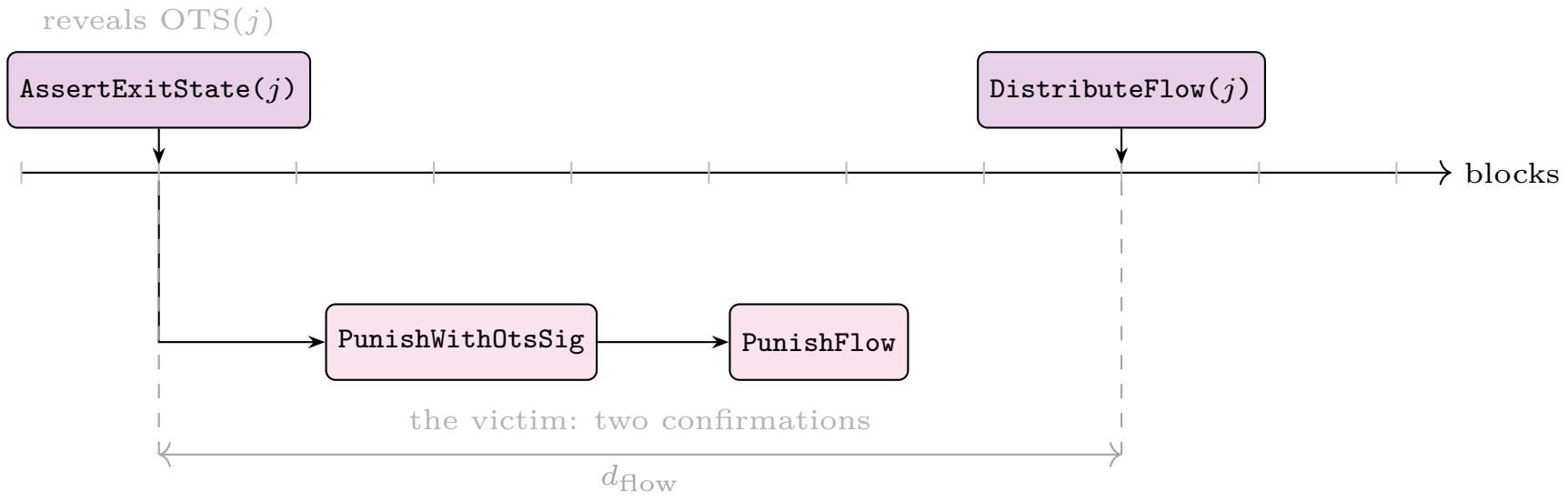
\begin{figure}[h]
\centering
\begin{tikzpicture}[x=1cm, y=1cm]
\draw[->, thin] (0,0) -- (10.4,0);
\node[lbl, anchor=west] at (10.45,0) {blocks};
\foreach \x in {0,1,...,10} \draw[gray!50] (\x,-0.08) -- (\x,0.08);

\node[al, anchor=south] (as) at (1,0.32) {AssertExitState($j$)};
\draw[fl] (as.south) -- (1,0.06);
\node[lbl, anchor=south, text=gray!60] at (1,0.95) {reveals OTS($j$)};

\node[al, anchor=south] (df) at (8,0.32) {DistributeFlow($j$)};
\draw[fl] (df.south) -- (8,0.06);
\draw[dashed, gray!70] (8,-0.06) -- (8,-2.05);

\node[bo, anchor=north] (po) at (3.2,-0.95) {PunishWithOtsSig};
\node[bo, anchor=north] (pf) at (5.8,-0.95) {PunishFlow};
\draw[fl] (1,-0.06) |- (po.west);
\draw[fl] (po.east) -- (pf.west);
\node[lbl, anchor=north, text=gray!60] at (4.5,-1.68)
  {the victim: two confirmations};

\draw[dashed, gray!70] (1,-0.06) -- (1,-2.05);
\draw[<->, gray!70, thin] (1,-2.05) -- (8,-2.05);
\node[lbl, anchor=north, text=gray!70] at (4.5,-2.08) {$d_{\text{flow}}$};

\node[note, anchor=north west, text width=118mm] at (-0.4,-2.6)
  {With $d_{\text{flow}}\approx 2c+g$ the victim wins the race and the
   cheater takes nothing. With $d_{\text{flow}}$ shorter the race is
   genuine, and losing it costs the
   victim the flow pot and nothing else. The non-flow punishment runs on
   its own clock, $T$, and no cheater can shorten that clock.
   So $d_{\text{flow}}$ is a race rather than a safety margin, and may be
   sized as one. The cheater pays $P$ for a chance at $F$ whichever way it
   goes, so $d_{\text{flow}}$
   decides how often the chance comes off; section \ref{bounded} sizes $P$
   against exactly that frequency.
   \txname{CommitPunish} does not appear in the figure. It spends a
   \txname{Setup} output, and \txname{Setup} reaches the chain only when
   somebody closes (section \ref{setup}). The cheater must publish
   \txname{Setup} in order to exit, and the cheater's own chain then needs
   two further confirmations to reach the assertion. The punisher may
   therefore send \txname{CommitPunish} in the block that follows
   \txname{Setup}, and the punisher stays two confirmations ahead.
   The figure asks no owner to be online. \txname{Setup} fixes every input
   the punishment spends, so a watchtower runs the whole punishment.};
\end{tikzpicture}
\caption{The race $d_{\text{flow}}$ governs. The victim must confirm two transactions
inside it; the cheater's reward for winning is bounded by the flow pot.}
\label{fig:race}
\end{figure}

Figure \ref{fig:race} shows what the victim must confirm inside
$d_{\text{flow}}$, and against what the cheater is racing.

The two constructions spend different parameters out of the routing
budget. The base construction spends $T$, and an operator wants to
\emph{raise} $T$. A wider dispute window survives congestion, an eclipse
of the node, or a watchtower that reacts slowly. This construction spends
the two short locks, and no operator wants to raise either beyond what the
race of this section and the race of section \ref{stale} need. The
parameter traded against routability is therefore not the parameter
that buys safety.

\subsection{An optional shortcut: blocking instead of racing}
\label{shortcut}

Blocking a stale assertion outright, rather than racing it, makes the race
of section \ref{race} cheaper. The mechanism this section gives for that is
optional: a party who declines it loses efficiency and loses no security.

\begin{rmk}
\label{yshortcut}
Let each owner derive a per-state secret $Y(k)$ from a seed fixed at
setup. The derivation may use any scheme with the two properties revocation
needs. A party given $Y(i-1)$ can produce $Y(k)$ for every $k<i$, and can
produce $Y(k)$ for no $k\geq i$. Each owner hands the counterparty $Y(i-1)$
on agreeing state $i$, which is the Poon-Dryja revocation discipline. The
scheme to use is the one Lightning specifies for its own revocation
secrets \cite{bolts}; the paragraph on cost below rules out the obvious
alternative. Give each of the two branch outputs of
\txname{XAssertExitState($i$)} one additional leaf,
$$\opc{CHASHV}(h_{Y_X}(i))\ \opc{CSIG}(K^{\bar X}),$$
spendable by the counterparty with the revocation secret of that state.

By the two properties above, the counterparty can open this leaf on every
assertion at or before $i-1$ and on none after it. So an owner who
asserts the current state is unaffected, and one who asserts a stale state
finds both branches spendable by the other side.
\end{rmk}

The shortcut does not buy the value of the branch outputs, which is
$\epsilon$ apiece. It replaces a race with a block.

A victim without the shortcut must confirm two transactions inside $d_{\text{flow}}$ to
stop a stale \txname{DistributeFlow($j$)}: \txname{PunishWithOtsSig} and
\txname{PunishFlow}. A victim with the shortcut spends \ioname{next\_flow}
directly and confirms one. The stale distribution is then dead and
\ioname{flow\_out} is untouched. No transaction then races the victim for
that pot, and the victim takes it through their own chain or through the
punishment under no deadline.

The shortcut therefore allows a smaller $d_{\text{flow}}$ at the same confidence, which
is a gain in the forwarding budget and not only in fees. The same leaf on
\ioname{next\_nonflow} does the same for the balance pot. The window there
is $T$, and that race is not tight, so the saving on that branch is a
saving in fees alone.

Three properties make the shortcut safe to add. The three are stated
separately, because a similar mechanism that lacked any one of them would
not be safe.

\paragraph{The counterparty cannot manufacture the opportunity.} The
asserting owner creates the output the leaf sits on, and the signature on a
chain's first transaction travels one way only. The counterparty therefore
cannot publish a stale assertion themselves in order to open the leaf. A
design in which the revocation secret opened an output holding a pot would
have to answer that objection. Here the outputs hold $\epsilon$, and there
is nothing to manufacture.

\paragraph{Releasing a value too early costs liveness and not funds.} The
ordering is the usual one. $Y_X(i-1)$ leaves only once its owner holds the
counterparty's signatures for state $i$. Getting that ordering wrong is
mild. The counterparty can kill the owner's exit chain, and the owner must
then run the counterparty's chain instead. That chain distributes both pots at the agreed state and pays that owner
what they are owed. The cost
is a lost unilateral exit and not a lost pot.

\paragraph{Discarding the secrets costs only efficiency.} A party who
keeps no revocation secrets falls back on the punishment of section
\ref{path}, which is complete on its own. No part of the construction's
security argument rests on the shortcut. That is why the shortcut appears
as a remark and not as a section.

\paragraph{The derivation must be the structured one.}
The naive reading of the two properties above is a hash chain,
$Y(k-1)=\mathcal{H}(Y(k))$. The direction is forced, because revealing
$Y(i-1)$ must not yield $Y(i)$. The seed therefore sits at the far end and
$Y(k)=\mathcal{H}^{L-k}(seed)$. The owner reveals values in increasing $k$
but produces them by walking back from $L$, so the first reveal is the most
expensive. It costs $L$ hashes, where $L$ is the greatest number of states
the channel may carry.

At the sequence number's own bound that is not a tradeoff to weigh but an
impossibility. Precomputing the chain stores $L$ values; recomputing costs
$L$ hashes per state. Checkpointing every $\sqrt{L}$ links brings both to
tens of thousands. That is survivable, and it is still absurd for a value
the owner must produce on every channel update.

The chain is therefore a way of stating the property and not an
implementation of it. The implementation is the structured derivation
Lightning uses for its own revocation secrets \cite{bolts}. That derivation
reaches the secret of an index by walking the bits of the index from the
seed. Any index costs a number of hashes logarithmic in $L$, from stored
state of constant size, with nothing precomputed. The receiving side keeps
one bucket per bit, which is some tens of entries and does not grow with
the channel, and derives any index already revealed.

A plain chain is better in one respect alone. The receiver keeps one value
rather than those few tens. That saving does not justify a producer cost
that does not terminate. We state the chain because it makes the property
legible, and we name the alternative because an implementer who takes the
recurrence literally builds a node that cannot open a channel of any
useful length.

A watchtower is given no revocation secret. A tower holding one could block
an assertion but could not take anything, and that trade is worse than
letting the tower punish.

\section{The shared pots}
\label{sigs}

The flow pot is one pot shared by the two owners, not one each. This
section is why, and the answer settles what an update has to sign.

\subsection{One flow pot, not one per owner}
\label{double}

A flow pot per owner, each of size $F$, costs double the locked capital:
$F$ is posted twice for $F$ of usable capacity. That is not the reason to
reject it.

The reason is that it pays every HTLC twice. With one pot per owner the two
\txname{DistributeFlow} transactions have disjoint inputs, so both can
confirm, and each emits a full set of HTLC outputs for state $i$. The same
payment hash then guards two outputs on chain, and whoever holds the preimage
claims both.

This is not an edge case. The base paper tells the counterparty to do the
thing that triggers it: when an owner starts a chain and stops responding,
the other owner runs their own chain to completion.

An attacker can also arrange it deliberately. She asserts, falls silent,
lets the counterparty assert in good faith, and then claims both copies of
an HTLC that pays her. She collects up to $F$ out of the counterparty's
pot.

A shared pot removes the possibility. The two \txname{DistributeFlow}
transactions conflict on \ioname{flow\_out}, so exactly one set of HTLC
outputs is ever created. The base paper relies on the same argument when it
places the HTLCs in \txname{FinalizeExit} and lets the two chains conflict
on \ioname{Initial\_Funds\_out}. Placing the HTLCs earlier keeps the
property only if something else still conflicts, and the pot is that
something.

\subsection{Each owner's per-state signing set}
\label{newmsgs}

A state update is one exchange in one direction. Each owner receives the
counterparty's signatures on the owner's own transactions, and on nothing
of the counterparty's.

The signature on \txname{CommitExit} travels one way only, and that matters.
An owner restoring an outdated backup publishes a stale
\txname{CommitExit($j$)}. If the counterparty held a signature on it, the
counterparty could complete that transaction themselves, force the one-time
signature over $j$ into the witness, and punish for the whole channel.

A shared pot could force the exchange to be two-way, and this paragraph
says why it does not. The two exit chains compete for the pots. If the
assertion itself spent a pot, the losing assertion would die, and an owner
who asserted and then stopped would leave a chain nobody could finish.
Recovering from that needs a signature travelling the other way.

Here the assertion spends neither pot (section \ref{path}). Both owners may
assert and both chains stay live. The competition moves down to the
distributions, and each pot carries its own contest. If Alice asserts and
stops, Bob asserts as well and distributes. Alice's distributions are then
dead, and nothing is owed to them.

\paragraph{One winner per pot, and not one state across both.} Both of an
owner's distributions descend from that owner's assertion, so a single
chain settles both pots at the state it asserted. The two chains are
another matter: Alice's \txname{DistributeFlow} and Bob's
\txname{DistributeNonFlow} share no input, so the flow contest and the
balance contest are decided separately. When both owners assert and
neither punishes, the flow may settle at one owner's state and the
balances at the other's.

Total value survives that outcome, because each pot is spent once and
Bitcoin conserves the rest. What the graph does not enforce is that one
state governs both pots. A mixed settlement arises only where a punishment
was available and unused: an owner facing a stale assertion punishes, and
the punishment of section \ref{bounded} takes both pots together. The
exposure therefore belongs to the absent owner, alongside the exposure
section \ref{wt} already gives them, and the set of states a contest may
draw on includes the ones an update left incomplete.

\begin{rmk}[Most of an update need not be signed when the update happens]
\label{presign}
Section \ref{newmsgs} says what an update signs. This remark says when the
signing has to happen, and the answer is not "when the update happens".

Remark \ref{wall} makes every state's remedies pre-signed, and the latency
of a payment pays for that. An update signs every covenant input of four
chains: each owner's exit chain at the new state, and each owner's
punishment chain bounded at it. That is twenty-two inputs in the
construction of section \ref{wtsplit}, and twenty without the split.

Only four of those inputs depend on what a payment changes. Each exit
chain's \txname{DistributeFlow} has two covenant inputs, and those four
name the idle shares of the flow pot and every HTLC in it.

Six more name the balances. Those six are the two
\txname{DistributeNonFlow} transactions and the balance-naming half of each
punishment chain. The remaining twelve turn on the state index $i$ and on
the channel's fixed parameters, and on nothing else.

A payment moves value within the flow pot and never touches the balances.
That is what the two-pot split of section \ref{placement} provides.

At any committed state, the eighteen non-flow signatures of the next state
are therefore already determined. So are the eighteen of the state after
that one. The pair is what matters here, because a payment is an HTLC
offered and then resolved: two updates, with no idle moment between them.
An implementation may sign all thirty-six while the channel is idle, and
leave four signatures for each update to make.

This saves no work. It moves the same work off the path a payment waits on.
In our implementation the shift covers about four fifths of an update's
signing.

The shift changes nothing about what is signed, and therefore nothing in
this paper's security argument. The signatures are the same signatures over
the same messages. Only the moment of signing moves.

An implementation doing this must compare the balances before using what it
prepared, because six of the eighteen signatures name them.

A second rule applies under the aggregate realisation of
\opc{Covenant-Check} (section \ref{covenantshapes}). Its early rounds need
a session of their own. Committing to a nonce twice under one session is
the one failure an aggregate signing protocol does not survive, and an
early round sharing a session identifier with an update round does exactly
that.

Under the script realisation each owner signs alone. No round precedes an
update, so the shift this remark describes has nothing to move there.
\end{rmk}

\section{A forwarding budget free of the dispute window}

\subsection{The forwarding budget}
\label{budget}

Five confirmations separate the unilateral path from the outcome of an
HTLC. They confirm \txname{Setup}, \txname{CommitExit},
\txname{AssertExitState}, \txname{DistributeFlow} and the spend of the HTLC
output. Two relative locks sit between them, and they are different locks.
Write $d_{\text{flow}}$ for the one between the assertion and
\txname{DistributeFlow}, which is the dispute budget of section
\ref{race}. Write $d_{\text{refund}}$ for the one on the refund leaf,
which section \ref{stale} adds and which runs from the height at which
\txname{DistributeFlow} confirms. The dispute window $T$ appears in
neither, and the rest of this section derives what does.

\paragraph{The model.} BOLT 2 derives a per-hop delta for a node holding
one incoming and one outgoing HTLC, from three quantities \cite{bolts}.
Write $c$ for the blocks between a broadcast and its inclusion in a block,
$g$ for the grace period a node waits on an unresponsive peer before
dropping to chain, and $\rho$ for a worst-case reorganisation depth. BOLT 2
reaches $2g+2c+3\rho$ for a node between two conventional channels, which
is 34 blocks at the values it calls reasonable: $c=12$, $g=2$ and
$\rho=2$. Those are the values used throughout this section, so that every
figure in it is comparable with the one deployed implementations are sized
against.

The derivation has two halves, following BOLT 2's own. In the first a
forwarder learns the fate of the HTLC it offered. In the second it acts on
what it learned, before the HTLC it accepted expires. A conventional
channel spends $g+c+\rho$ on the first and $g+c+2\rho$ on the second.

\paragraph{The first half on this construction.} An HTLC output does not
exist until the exit chain has run, which is what lengthens this half. A
forwarder that gives up on its peer waits $g$, confirms \txname{Setup},
\txname{CommitExit} and \txname{AssertExitState}, waits $d_{\text{flow}}$,
and confirms \txname{DistributeFlow}. Only then is there an HTLC output to
spend. Its own refund waits $d_{\text{refund}}$ from that confirmation and
then takes a confirmation of its own, and a reorganisation $\rho$ deep may
still let the party downstream claim after it:
$$g \;+\; 5c \;+\; d_{\text{flow}} \;+\; d_{\text{refund}} \;+\; \rho.$$

One case absorbs $d_{\text{refund}}$ rather than paying it. The refund also
waits for the absolute expiry $T_k$, so an HTLC still far from expiry when
\txname{DistributeFlow} confirms spends the relative lock inside the
absolute one. The sum above is for the case that does not, which is an exit
landing near expiry, and that is the case a forwarder advertises for.

\paragraph{The second half depends on the channel the payment arrived
on.} Against a conventional incoming channel it is BOLT 2's own,
$g+c+2\rho$. Against a twin-track incoming channel the forwarder must
traverse a second exit chain to collect what it is owed. The claim leaf
carries no relative lock, by section \ref{htlc}, so only
$d_{\text{flow}}$ applies on that side:
$$g \;+\; 5c \;+\; d_{\text{flow}} \;+\; 2\rho.$$

Summing the halves gives the three combinations, with
$d_{\text{flow}}=2c+g$ and $d_{\text{refund}}=c+g$ from sections
\ref{race} and \ref{stale}:

\begin{center}\small
\begin{tabular}{llr}
\toprule
outgoing / incoming & $\Delta$ & at BOLT 2's values \\
\midrule
conventional / conventional & $2c+2g+3\rho$ & 34 \\
twin-track / conventional & $9c+4g+3\rho$ & 122 \\
conventional / twin-track & $8c+3g+3\rho$ & 108 \\
twin-track / twin-track & $15c+5g+3\rho$ & 196 \\
\bottomrule
\end{tabular}
\end{center}

\paragraph{A twin-track channel places a requirement on its neighbour's
other channels.} The third row is the one that does not describe a channel
at all. BOLT 2 takes the delta across a node from its \emph{outgoing}
channel, while the second half of the timeline runs on the incoming one, so
a node forwarding out of a twin-track channel into a conventional one must
advertise 108 on the conventional channel rather than the 34 it would
otherwise. A node cannot know in advance which of its channels a payment
will arrive on, so it must advertise the largest figure any of them
requires. This construction therefore costs something on channels that do
not use it, which no single-number delta can express.

\paragraph{The exit chain is counted serially.} \txname{Setup},
\txname{CommitExit} and the assertion carry no relative lock between them
and every transaction is version 2, so the topology restrictions of BIP 431
do not apply and a miner may take all three in one block. Counting them as
one inclusion removes $2c$ from each twin-track half, giving 98 and 148 in
place of 122 and 196. This paper does not claim those figures. A defender
under a deadline cannot choose whether a miner takes its whole chain, while
an attacker who merely wants the coincidence has as many attempts as it
likes --- which is how section \ref{wtfirst} reaches the opposite
conclusion about the same fact. The figures above assume the defender gets
no help and the attacker does.

\paragraph{The same derivation on the base construction.} The base
construction's exit chain is \txname{CommitExit}, \txname{AssertExitState},
the dispute window, \txname{FinalizeExit} and the spend of the HTLC output,
with no \txname{Setup} confirmation in front of it and no second relative
lock behind it. Its halves are $g+4c+T+\rho$ and $g+c+2\rho$, so

$$\Delta_{\text{base}} \;=\; 2g \;+\; 5c \;+\; T \;+\; 3\rho \;=\; 70+T .$$

\begin{center}
\begin{tabular}{lrrr}
\toprule
dispute window $T$ & base $\Delta$ & this paper $\Delta$
  & hops of each in 1008 \\
\midrule
40 blocks  & 110 & 122 & 9 / 8 \\
144 blocks (1 day) & 214 & 122 & 4 / 8 \\
432 blocks (3 days) & 502 & 122 & 2 / 8 \\
\bottomrule
\end{tabular}
\end{center}

The last column divides the 1008-block default route budget
\cite{ldk_cltvbudget} by each delta. At $T=40$ this construction costs
twelve blocks more than the base one, and those twelve blocks are the
\txname{Setup} confirmation that section \ref{setup} buys privacy with:
$c$ exactly, and the only term in which the two differ once $T$ is set
aside. The two are level at $T=52$, and beyond it the base construction
pays a block for every block of its window while this one pays nothing.

The result is the absence of $T$, and the table is how it reads. A window
of three days costs the base construction 502 blocks of a sender's budget
and this construction 122. Two twin-track links in succession cost 196
whatever the window, against $106+2T$ for two base links, which is 186 at
$T=40$ and 970 at $T=432$.

\subsection{The dispute window's remaining hold on the balances}

The dispute window still governs the balances. Each owner still waits $T$
for their own money. The construction releases only the value in flight,
and releases at most $F$ of it. The claim is therefore narrow. The
construction makes the channel a better \emph{forwarding} hop. It does not
make the channel faster to close.

\section{Security}

\subsection{A cheater's maximum gain}
\label{p2}
\label{bounded}

A cheater asserts a stale $j<i$. The assertion reveals the cheater's
one-time signature over $j$, and the victim punishes. The construction
chooses what the punishment does with the two pots, and this section states
the choice.

\paragraph{The punishment need not confiscate.} Nothing in the construction
requires \txname{PunishAlice\allowbreak NonFlow($i$)} to pay the whole pot to the
victim. The transaction is pre-signed at state $i$, so it may name any
split of that pot that depends on $i$ alone. The one-set-per-state property
asks for nothing more: the leaf admits every $j<i$, and the payout never
mentions $j$. The general form transfers a penalty $P$:
$$\text{Bob receives } B_{BAL}(i)+P, \qquad
  \text{Alice receives } A_{BAL}(i)-P.$$
The value $P = I_{BAL}-F$ gives confiscation, which is what the base paper
does and what Poon-Dryja does. The value $P=0$ gives a pure override: the
balances settle where they belong, and the cheater pays nothing. Neither
extreme serves the owners, and the argument against confiscation is not
generosity towards cheats.

Consider an owner whose database has silently rolled back. A restore from a
backup does this, and so does a crash that loses the last few updates. That
owner asserts a state they sincerely believe to be current. Confiscation
cannot distinguish them from a thief. Under $P=I_{BAL}-F$, an operational
failure with no dishonesty in it costs its victim everything they hold.

\paragraph{The pot that pays the penalty.} The flow punishment transfers a
penalty of its own. \txname{PunishAliceFlow($i$)} sweeps the flow pot, so
the cheater forfeits $f_A(i)$, their own share of the flow at the honest
state. That share lies between $0$ and $F$.

The construction keeps that sweep and charges the further penalty $P$ on
the non-flow pot. The flow punishment stays a plain sweep, with no HTLC
outputs to rebuild inside a punishment, and only one row of the table in
section \ref{path} names a different payout. The realised penalty is
$$f_A(i) + P \;\in\; [\,P,\; F+P\,].$$
The lower end of that interval is a real case. An owner who has routed
their float away holds nothing in flight, so $f_A(i)$ is zero for them, and
a busy forwarding node sits in that condition most of the time. The term
$P$ keeps the penalty above zero for exactly the owners who close channels
most often.

\paragraph{The state a punishment settles at.} The payout above names
$i$, and $i$ is the punisher's choice. A punishment pre-signed at any bound
$k>j$ admits the same assertion, because the leaf tests $j<k$ and nothing
in it says how recent $k$ is. A punisher that kept the whole history
selects the bound whose split it prefers. Write $D$ for the width of the
victim's non-flow entitlement across the bounds a punisher may still use:
$$D \;=\; \max_{j<k\le i} A_{BAL}(k) \;-\; \min_{j<k\le i} A_{BAL}(k).$$
Selection alone moves the victim's payout by up to $D$, on top of $P$.

$D$ is as wide as the rollback is deep. Every settlement moves the
non-flow split, by section \ref{ledger}, so the splits a punisher may
choose among are the splits signed between the asserted state and the
current one. An owner who has been paid throughout holds its largest
balance at the latest state, and a punisher minimising that owner's
payout reaches for the earliest bound still in range.

So $D$ is neither a correction term nor a constant: it is the distance
between where an owner believes the channel is and where it is, priced
in the balance that moved in between.

A cheater is not owed protection from it and does not get it. An owner
that asserts a stale state deliberately chose the distance, and the
punisher's freedom to settle anywhere above it is the deterrent working
rather than a cost the construction has to bound. What the next
paragraph states is the condition under which an owner who did \emph{not}
choose it is covered.

\paragraph{The requirement the bound places on an implementation.} The victim loses $f_A(i)+P+D$, and
$D$ is the term an implementation controls. A punisher settles at a bound
of its choice among those above the asserted state, so $D$ is the width
of the victim's entitlement across the states between the one it asserted
and the one the channel reached.

An owner that asserts the state before the current one leaves exactly one
bound to choose from, and $D$ is then a single state's movement. An owner
that has rolled back further leaves more, and the loss grows with the
distance. The bound is therefore a condition on how far behind an owner
can be when it asserts, rather than a property of the graph, and section
\ref{quit} states what an implementation owes for it to hold.

\paragraph{A limit on the movement bounds the loss.} The movement an owner
forfeits is narrower than $D$, and it is the quantity an implementation can
hold down. A punisher minimising the victim's payout settles at the bound
whose split is lowest, so the victim receives that lowest entitlement and
loses the distance from the entitlement it holds down to it. That distance
is at most $D$, because $D$ is a width across a range that contains the
state the channel reached. Write $V$ for a limit an implementation places
on that distance, across the states whose record the owner cannot yet show
to be recoverable. An owner forced to assert from inside that window loses
at most
$$f_A(i)+P+V \;\le\; F+P+V.$$
The bound belongs to the implementation rather than to the graph, and it
holds only while the limit is enforced. An owner whose own record and whose
remote copy failed together asserts from outside the window and has no
bound of this kind.

\begin{rmk}
A limit of that kind is enforceable at the moment an update is proposed. An
implementation that retains the entitlement at every state it cannot yet
show to be recoverable can compare the entitlement it holds against the
lowest of them, and refuse an update that would carry the difference past
$V$. The refusal works because the difference is a quantity that refusing
an update reduces. The flow share $f_A(i)$ is not such a quantity, since
refusing a payment does not shrink an owner's share of the flow pot. A
limit that counted the flow share would, once that share alone passed $V$,
refuse every update from then on. That is why the flow share belongs in the
loss and not in the limit.
\end{rmk}

\paragraph{The payoff.} Write $r$ for the cheater's chance of winning the
flow race. The two clocks leave that one race open. The non-flow punishment
runs against $T$, a window sized for an absent victim, while the flow
punishment runs against the short $d_{\text{flow}}$.

\begin{center}\small
\begin{tabular}{lll}
\toprule
the victim wins & the cheater receives & against behaving \\
\midrule
both races & $A_{BAL}(i)-P$ & loses $f_A(i)$ and $P$ \\
the non-flow race only & $A_{BAL}(i)-P+f_A(j)$ & gains the stale flow, pays $P$ \\
the flow race only & $A_{BAL}(j)$ & gains the stale balances, loses $f_A(i)$ \\
neither race & $A_{BAL}(j)+f_A(j)$ & keeps the whole stale state \\
\bottomrule
\end{tabular}
\end{center}

The lower two rows are the ones that reach the balances, and both require
the non-flow punishment to miss $T$. Nothing in the construction excludes
them. $T$ exceeds $d_{\text{flow}}$ by a wide margin, which makes those
rows unlikely rather than impossible: a punishment that is broadcast still
has to be mined, and a victim that is absent, eclipsed or unable to pay the
feerate for the length of the window answers neither race. The construction
offers no defence beyond the length of $T$ itself, and section \ref{wt}
delegates the watching rather than removing the requirement to watch.

The two upper rows are therefore the ones the penalty governs, and the
condition below is conditional on reaching them. Given a non-flow
punishment that confirms inside $T$, cheating is unprofitable whenever
$$P \;>\; r\,f_A(j) - f_A(i),$$
The worst case is a cheater with no flow share of their own who asserts a
stale state holding the whole pot. That case requires
$$P \;>\; r\,F.$$

Two things follow. First, the condition does not mention the cheater's
balance. The base construction leaves a residual case: an owner whose
balance has fallen below the flow ceiling, for whom a stale assertion is a
bet worth making. That case does not arise under this condition, and
section \ref{p1} examines it. Second, $P$ can be small, because $rF$ sizes
it rather than $F$. The factor $r$ is the chance of beating a watchtower
over $d_{\text{flow}}$ blocks, and the argument of section \ref{p3} already puts $F$ at a
hundredth of a large channel.

\paragraph{Poon-Dryja cannot charge a chosen penalty.} The choice of
$P$ follows from the anchoring of the punishment. Here the punishment
attaches to an outpoint fixed by \txname{Setup}. In Poon-Dryja it attaches
to the commitment the cheater published. Three consequences separate the
two designs, and each one alone settles the question.

The Poon-Dryja remedy is a key, not a transaction. The revoked output
offers the victim a spending path guarded by the revocation key. A key
authorises a spend without apportioning the money: the victim signs and
then pays the output anywhere, and Bitcoin gives the script no covenant
with which to insist otherwise. A pre-signed transaction fixes its outputs
at signing, and that fixing is the freedom this section uses.

A covenant would not supply the missing split, because the order of events
forbids it. The script that would name the honest split sits in the
cheater's commitment at state $j$, and the owners wrote that script at
state $j$. A penalty settling at $i>j$ would need the amounts of state $i$
inside a script that state $i$ had not yet produced. Here the owners sign
the punishment for state $i$ \emph{at} state $i$, and the punishment spends
outpoints that no state changes. The staleness proof and the payout stay
separate: the leaf speaks about $j$, and the outputs speak about $i$.

A pre-signed Poon-Dryja remedy would also cost $\bigO(N)$ in storage. The
remedy would spend the revoked commitment, so it would name that
commitment, and the channel holds one commitment per state. The
per-commitment secret exists to avoid exactly that storage. One set of
transactions covers every $j<i$ here because the punishment never mentions
the cheater's transaction.

A further obstacle sits in the payout itself. The cheater's commitment
\emph{is} the stale split: the victim's own balance at state $j$ is an
output of it, and the victim owns that output on confirmation. Settling at
$i$ would mean clawing money back across an output the victim already
holds. Section \ref{path} says why the same obstacle is absent here. The
assertion spends neither pot, so both pots still sit at their
\txname{Setup} outpoints when the punishment fires, and the punishment has
something left to re-split.

\begin{rmk}
eltoo \cite{eltoo} reaches the other extreme, $P=0$. It makes the
transaction of one state rebindable onto the transaction of any lower
state.
\texttt{SIGHASH\_}\allowbreak\texttt{ANYPREVOUT} \cite{bip118} provides
that rebinding, and it requires a consensus change. The two established
positions are therefore confiscation without a soft fork and no penalty
with one. A chosen $P$ is a third position, and OTS-PC reaches it because
the construction already carries the staleness proof outside the cheater's
transaction. Section \ref{releltoo} sets the two constructions against each
other in full.
\end{rmk}

\begin{rmk}
A chosen $P$ relaxes none of the deadlines. The balances settle at the
punisher's state only when the punishment confirms inside $T$. Against an
absent victim, a stale assertion stands. The penalty $P$ governs the
cheater's payoff when the punishment fires, and not whether the victim must
fire it.
\end{rmk}

\subsection{The expired-HTLC race}
\label{stale}

Consider an HTLC whose absolute expiry $T_k$ has passed by the moment the
flow is distributed. The case is ordinary: an HTLC may sit in flight for a
long time, and an exit may happen at any moment. The HTLC output then
appears on chain with its refund leaf past its absolute lock. One party
holds the preimage, the other party may refund at once, and the two race
for the same output. The holder of the preimage can lose a payment that
belongs to them.

A relative lock $\opc{CSEQV}(d_{\text{refund}})$ on the refund leaf
defeats this. The refund cannot be spent until $d_{\text{refund}}$ blocks
after \txname{DistributeFlow} confirms, regardless of how long ago $T_k$
passed, while the claim leaf has no timelock of any kind. The holder needs
only to observe the distribution and get one transaction confirmed inside
$d_{\text{refund}}$. The lock is a second one, distinct from the
$d_{\text{flow}}$ that gates \txname{DistributeFlow} itself, and section
\ref{budget} charges both.

The leaf keeps the absolute lock $T_k$ as well. Routing requires absolute
expiries that agree across hops. The relative lock is an additional
condition on the same leaf, and not a replacement for the absolute one.

\begin{rmk}
The BOLT requirement that a party act within \texttt{to\_self\_delay} has
the same structure. One difference separates them. A preimage decides this
race, and the victim already holds that preimage for a payment live in the
current state. A revocation secret kept per state decides the BOLT race.
This leaf therefore adds no per-state storage.
\end{rmk}

\section{Watchtowers}
\label{wt}

A watchtower is a party that holds pre-signed punishments with one input
left open. Only a cheater can supply the witness for that input. The tower
receives nothing else. It holds no key that can move channel funds. It
watches one thing, the counterparty's assertion. It retains a constant
amount of data: one set of punishments per channel, and each set replaces
the set the tower held for the preceding state.

Section \ref{placement} supports that retention bound. Every input a
punishment spends comes from \txname{Setup} or from the punishment itself.
No input comes from the party being punished. The ordering comparison in
the punishment's leaf covers every stale $j<i$, so one set suffices for
all of them.

Section \ref{setup} leaves \txname{Setup} unbroadcast in the cooperative
case, and that choice costs a tower nothing it can store. A tower has work
to do only when a cheater asserts, and the cheater's assertion descends
from \txname{Setup}, so the cheater has published \txname{Setup} already.
What the choice does cost a tower is time, because the cheater chooses when
that publication happens; section \ref{wtfirst} gives the case where it
happens in the block that carries the assertion.

Throughout this section, $X$ denotes the owner and $Y$ denotes $\bar X$,
following the base paper's convention for the places where the subscripts
would otherwise collide. The prefix \txname{WTX-} marks a transaction that
$X$'s watchtower holds.

\begin{rmk}
Three features distinguish this watchtower from the base paper's, and the
bounded penalty of section \ref{bounded} causes all three. The non-flow
punishment is two transactions rather than one (section \ref{wtsplit}). A
delegated tower punishes from a root of its own, behind a relative lock,
rather than from the owner's root (section \ref{wtfirst}). The reward sits
on the flow punishment, where the tower can see it (section
\ref{wtreward}). The two designs share the retention bound and the
blindness to keys.
\end{rmk}

\subsection{The root a punishment spends}
\label{wtfirst}

\txname{Setup} gives each owner a dispute root, and each owner who
delegates to a watchtower a second root for it:

\begin{center}\small
\begin{tabular}{lll}
\toprule
output & spent by & lock \\
\midrule
\ioname{X\_Disputes\_out} & $X$'s own punishment of $Y$ & none \\
\ioname{WTX\_Disputes\_out} & $X$'s watchtower's punishment of $Y$ &
  $\opc{CSEQV}(w)$ \\
\bottomrule
\end{tabular}
\end{center}

\txname{Setup} carries the mirror pair for $Y$. An owner who delegates to
nobody receives \ioname{X\_Disputes\_out} alone. \txname{Setup} omits
\ioname{WTX\_Disputes\_out} rather than funding it with nothing, and it omits the reward output
of section \ref{wtreward} on the same terms.

\paragraph{The tower does not share the owner's root.} Every
punishment of one punisher spends \emph{the same} root.
Writing $N$ for the state the owner has now reached,
\txname{CommitPunishY($i$)} and \txname{CommitPunishY($N$)} differ in their
leaf, and they consume the same output. At most one of the two can
confirm. A party holding the set bounded at $i$ therefore holds a
transaction that can consume the root which the owner's current set at
$N>i$ needs.

Such a set pays the wrong amount. Section \ref{bounded} settles the
balances at the punisher's state, so the set bounded at $i$ pays
$A_{BAL}(i)$ rather than $A_{BAL}(N)$. The owner loses every unit of
balance that moved their way between state $i$ and state $N$.

A tower acquires such a set easily. A tower that declines further sets
keeps the one it has. A tower that lags behind the owner also keeps an old
set, and may win the race by accident. A tower that wants the old set to
pay waits for the balances to move, and then lets the counterparty assert
a state older than the tower's own bound. The counterparty forfeits
$f_A(i)+P$ for that assertion, settled at the tower's bound $i$ as
section \ref{bounded} settles every punishment at the punisher's. The forfeit bounds the attack without
removing it, because $r\,F$ sizes $P$ and nothing sizes $P$ against the
drift of the balances. A separate root confines a tower's reach to a
strict subset of its owner's reach.

\paragraph{The tower's root is locked.} The lock lets a present owner
punish for themselves. Section \ref{wtreward} places the reward on the
tower's chain and not on the owner's chain. An owner who spends the pots
within $w$ blocks therefore pays nobody. An absent owner spends nothing,
and the tower defends the channel $w$ blocks into the window and collects
the reward.

The owner's own root carries no lock. Section \ref{race} needs that
absence. An unlocked root lets the victim confirm \txname{CommitPunish} in
advance and hold the head start that the flow race requires.

\paragraph{The lock sits at the root.} Remark \ref{wall} forbids
anchoring the lock to anything the cheater creates. Within the punishment
chain, the only other candidate is \txname{PunishWithOtsSig}. That
transaction alone cannot confirm in advance, because its witness is the
cheater's signature over $j$.

A lock placed after \txname{PunishWithOtsSig} would add $w$ blocks
\emph{inside} the window the tower is racing. On the flow path, $d_{\text{flow}}$ would
grow by $w$. Section \ref{budget} spends $d_{\text{flow}}$ in place of the dispute
window, and every forwarded payment on every channel pays for every block
of $d_{\text{flow}}$, including the payments on channels where nobody cheats.

A lock at the root runs concurrently with the cheater's own exit when
\txname{Setup} is already $w$ blocks old, and the construction does not
guarantee that it is. \txname{Setup}, \txname{CommitExit} and the assertion
carry no relative lock between them, and section \ref{setup} leaves
\txname{Setup} off the chain while the owners cooperate. A cheater may
therefore confirm all three in one block. The tower's root is then created
in the same block as the assertion it answers, and $w$ of the tower's
budget has still to run.

That costs one clock rather than both. The cheater's
\txname{DistributeFlow($j$)} matures $d_{\text{flow}}$ blocks after that
block and the tower's root $w$ blocks after it, so a tower holds
$d_{\text{flow}}-w$ blocks for its two confirmations instead of
$d_{\text{flow}}$. Section \ref{race} already treats $d_{\text{flow}}$ as a
race rather than a margin, so the subtraction comes off a budget that is
tight to begin with. The non-flow side keeps $T-w$, and section
\ref{wtsplit} fits three confirmations in $T$ with room that $w$ does not
exhaust.

A present owner loses nothing to this, because the owner's own root carries
no lock. What a coincident exit costs is the delegated defence of the flow
pot, and $F$ bounds that. An owner who wants the flow pot defended against
a cheater who opens and exits in one block must either watch for
themselves or keep $w$ below what section \ref{race} leaves after two
confirmations.

\begin{rmk}
The separate root gives the owner preference, and not a guarantee. The
lock runs from \txname{Setup}. A cheater may publish \txname{Setup}, let
more than $w$ blocks pass, and only then assert. Owner and tower are both
ready at that point, and the two race in the mempool. The owner is online
by assumption and usually wins the race. The delay gains the cheater
nothing either, because it gives the victim room to assert honestly and
take the channel on the cheap path.

A lost race costs the owner no part of the root, and it costs more than a
reward when the tower's set is older than the owner's. Separate roots stop
two \txname{CommitPunish} transactions from conflicting; they do not
separate \ioname{nonflow\_out}, which both chains reach. A tower winning
with a set bounded at $k<N$ settles the balances at $A_{BAL}(k)$, so the
owner loses the drift between $k$ and $N$ as well as the reward. That is
the exposure the paragraph above describes, arriving by accident rather
than by the tower's design.

An honest tower that merely lags carries two further gaps. It cannot
punish an assertion $j$ with $k\le j<N$ at all, because its leaf admits
only $j<k$. And for $j<k$ it secures the pot at the split it recorded. An
acknowledgement bounds what the tower was given and nothing more: it
cannot retract copies of signatures already sent, and it cannot
demonstrate deletion.
\end{rmk}

\begin{rmk}
No construction can give the tower the preference instead. The game
theory recommends the opposite assignment. A \emph{preferred} tower would
be a better-incentivised tower, because it could rely on collecting the
reward, and it could then serve on credit rather than on a fee paid in
advance.

That assignment is unenforceable. The two owners build the graph and sign
it. A tower sees only the set it receives, and that set says nothing about
what the other \txname{Setup} outputs permit. Two owners can always sign
themselves a faster path and arm their towers with a slower one, and no
tower can detect the arrangement. The same fact makes preference for the
owner self-enforcing: whoever builds the graph decides the order.
\end{rmk}

\begin{rmk}
Three bounds constrain $w$. A short $w$ makes an owner who merely restarted
pay for a punishment that owner would have made themselves. A long $w$
leaves the tower unable to fit $w$ plus three confirmations inside $T$,
and the fixture's $T=432$ admits almost every useful value on that count.
The binding one is the flow clock: against the coincident exit above, a
tower needs $w$ plus two confirmations inside $d_{	ext{flow}}$, which a
$d_{	ext{flow}}$ sized as a race does not supply. The first two bounds
leave $w$ free and the third does not, so an owner choosing $w$ is choosing
how much of the flow pot a delegated tower can defend. The owner pays the
reward and should choose the value.
\end{rmk}

\subsection{The chain, and which half has a deadline}
\label{wtsplit}

A punishment does two distinct things, and only one of them races a
clock.

\begin{center}\small
\begin{tabular}{lcc}
\toprule
 & must confirm inside $T$ & names the balances \\
\midrule
taking the pots from the cheater & \textbf{yes} & no \\
dividing what was taken & no & \textbf{yes} \\
\bottomrule
\end{tabular}
\end{center}

Taking the pots is urgent. The cheater's \txname{DistributeNonFlow}
matures at the end of the dispute window and sweeps whatever still sits at
the pot's outpoint. Dividing the proceeds is not urgent. Once the pot sits at an
output that only the punishment chain can reach, no other party can touch
the money, and the owner may return to it at any moment. The non-flow path
therefore puts the two actions in separate transactions:

\begin{center}\small
\begin{tabular}{@{}l@{\;\;}l@{}}
\txname{WTX-CommitPunishY($i$)} & spends \ioname{WTX\_Disputes\_out} \\
\quad$\rightarrow$ \txname{WTX-PunishYWithOtsSig($i$)} & carries the
  cheater's \opc{OTS}($j$) \\
\qquad$\rightarrow$ \txname{WTX-PunishYFlow($i$)} & sweeps
  \ioname{flow\_out} \\
\qquad$\rightarrow$ \txname{WTX-CommitSplitNonFlow($i$)} & sweeps
  \ioname{nonflow\_out} \\
\qquad\quad$\rightarrow$ \txname{WTX-SplitNonFlow($i$)} & divides it \\
\end{tabular}
\end{center}

\txname{WTX-CommitSplitNonFlow($i$)} spends \ioname{nonflow\_out} and the
preceding authorisation and pays the \emph{whole} amount to a single
output, \ioname{to\_split($i$)}, which only
\txname{WTX-SplitNonFlow($i$)} can spend. It names no balances.
\txname{WTX-SplitNonFlow($i$)} spends that output and pays
$A_{BAL}(i)-P$ and $B_{BAL}(i)+P$, with the trimming rule of section
\ref{bounded} where $A_{BAL}(i)<P$.

\begin{center}\small
\begin{tabular}{lcc}
\toprule
per state & tower & owner \\
\midrule
\txname{WTX-CommitPunishY($i$)} & yes & yes \\
\txname{WTX-PunishYWithOtsSig($i$)} & yes & yes \\
\txname{WTX-PunishYFlow($i$)} & yes & yes \\
\txname{WTX-CommitSplitNonFlow($i$)} & yes & yes \\
\txname{WTX-SplitNonFlow($i$)} & \textbf{no} & yes \\
\bottomrule
\end{tabular}
\end{center}

The owner gives the tower every transaction that carries a deadline, and
no other transaction. The owner publishes the last transaction on their
own return, without haste, because the funds already sit at an output that
only the owner can reach.

\paragraph{Depths.} The prefix of the chain races the clock, and the whole
chain does not. Count the confirmations up to the transaction that spends
a pot. \txname{CommitPunish} is the first, \txname{PunishWithOtsSig} the
second, and each pot spend the third. The division is a fourth
confirmation, and it falls \emph{outside} $T$. Once
\txname{WTX-CommitSplitNonFlow($i$)} confirms, \ioname{nonflow\_out} is
spent, and the cheater's \txname{DistributeNonFlow} has nothing to mature
into.
Three confirmations therefore size $T$.

\paragraph{The flow path is one transaction.} \txname{PunishXFlow($i$)}
sweeps the flow pot to the punisher. Section \ref{bounded} keeps that
sweep plain, so no punishment rebuilds HTLC outputs with their claim and
refund leaves. The sweep names no balances. A level 1 tower also knows the
\emph{size} of the flow pot already, because it sees the committed total
split into $I_{BAL}-F$ and $F$. A commit-and-split on this path would
spend a transaction and an $\epsilon$ to hide a visible quantity.

\paragraph{\txname{WTX-SplitNonFlow} stays with the owner.} \ioname{to\_split($i$)} is
spendable by \txname{WTX-SplitNonFlow($i$)} alone, and the table above
gives that transaction to the owner and not to the tower. A tower that
punishes therefore moves the balance pot to an output only its client can
divide. An owner who has lost that transaction leaves the pot resting
there.

The owner's copy must therefore be recoverable, and for every bound a
tower may still punish at rather than for the current one alone: the
transaction differs per bound, because it spends an output carrying the
one-time signature for that state. A retention window shorter than the
furthest a tower may lag leaves a bound whose split nobody holds, and the
pot then rests at \ioname{to\_split} until the owner produces a
transaction they no longer have. An implementation that keeps the splits
in the state backup of section \ref{quit} must size that window against
the tower's acknowledged bound, and a holder of the backup who withholds
it delays the division without being able to take the money.

\paragraph{The cost of the split.} The split costs one transaction per
state, five rather than four, and one more $\epsilon$ on the non-flow
dispute chain. Retention stays $\bigO(1)$, because each set replaces the
set for the preceding state. The constant grows and the order does not.
The existing signing round gains one slot, and the owners exchange no
additional round and no additional message.

\begin{rmk}
One fact permits both the separation and the bounded penalty. The proof of
staleness and the payout are independent of each other: the leaf speaks
about $j$, and the outputs speak about $i$. Moving the payout one
transaction further down the chain therefore costs the punishment nothing
in what it proves. Poon-Dryja offers nothing to move, because its remedy
is a key, and a key authorises a spend without apportioning the money.
\end{rmk}

\subsection{A tower's knowledge of the channel}
\label{wtprivacy}

A level 1 tower sees the committed total split into $I_{BAL}-F$ and $F$,
so it learns the in-flight ceiling. The set it holds tells it two further
quantities: the dispute timeout, and the state number its set is bounded
at. The tower does not learn the balances. One transaction names the
balances, \txname{WTX-SplitNonFlow($i$)}, and the owner never hands that
transaction to a tower.

Section \ref{bounded} gives this omission its weight. A punishment that
settles the balances at the punisher's state must name those balances in
some transaction. A tower holding that transaction, set after set, would
learn the channel's whole balance history at the granularity of an
update. Section \ref{wtsplit} puts the deadline on the transaction that
takes the pots, and leaves the division free of one. The owner can
therefore keep the division to themselves.

\subsection{Paying the tower}
\label{wtreward}

A separate dispute root lets the graph reward a tower for publishing a
valid punishment, and the base paper observes the same thing. The reward
belongs in \txname{WTX-PunishYFlow($i$)}. The tower holds that
transaction and publishes it, so the tower can inspect the reward before
it agrees to watch the channel. The reward comes out of the punisher's own
share. The counterparty's money stays untouched, and the two owners need
not agree on the amount.

That placement separates what the tower is paid from what the tower
knows. On the non-flow path the reward would land on a transaction the
owner withholds, so the tower could not inspect its own payment and would
have to take the amount on trust. On the flow path the tower inspects the
payment and reads no balance. An owner renting a tower therefore neither
opens the balances to it nor trusts it for the amount, and the
confiscating form buys nothing a blind tower does not give.

The reward prices the act of publishing, and the graph can price nothing
else. A tower earns the reward when it broadcasts a valid punishment,
which is the work an absent owner cannot do. Availability between
punishments is a separate service, and no output in the graph can pay for
it: a channel nobody cheats on owes the tower nothing, however long the
tower watched. A commercial tower charges for availability on its own
terms, and the reward settles only the part the graph itself enforces.

\txname{Setup} funds the flow pot with the float share, and the pot is
never empty, so the graph always has a source for the reward. The reward
comes out of what the punishment pays the punisher, which is the pot less
$\epsilon$, less the speedup output, and less the reward. Spendable
capacity is untouched, because the output exists only on the punishment
path.

The size of the reward is a risk decision and not only a fee. The amount
must exceed the tower's cost of confirming a transaction, and $\epsilon$
bounds what the graph can pay. Paying a reward while holding the
punisher's recovery constant takes a larger float, and a larger float
places more value in the pot that a dispute contests, so the reward is
bought with exposure to a failure to act in time. An owner who delegates
to nobody sets no reward, and \txname{Setup} then omits the output. The
alternative would pay the owner's own address, which adds a transaction
and moves money the owner already holds inside the pot.

\begin{rmk}
The channel need not fix the reward address at open. The owners sign each
state afresh. A tower that changes its address collects at the new address
from the following state onward, and the sets it already holds pay the old
address. The tower controls both addresses, so the overlap concerns the
tower alone, and the owners re-sign nothing out of band.
\end{rmk}

\subsection{The arming exchange, and the one set a tower refuses}
\label{wtarm}

Delegation is five messages in three exchanges. Writing $X$ for the channel
and $i$ for the state a punishment set is bounded at:

\begin{center}\small
\begin{tabular}{ll}
\toprule
the owner sends & the tower answers \\
\midrule
\texttt{arm}($X$, $i$, \textit{set}) & \texttt{armed}($X$, $i$) \\
\texttt{forget}($X$) & --- \\
\texttt{holding?} & \texttt{guarding}($X$, $i$), one per channel \\
\bottomrule
\end{tabular}
\end{center}

This paper chooses these names to describe the operations. None of them
belongs to a standard.

\texttt{arm} carries four transactions, in either arrangement of the
non-flow path. Where the non-flow punishment is a single transaction, four
is the whole chain. Under section \ref{wtsplit} the chain is five and the
fifth is the one a tower is not given: it divides the balances, has no
deadline, and stays with the owner. A tower is therefore armed with four
transactions and never with five.

One message serves both the first arming and every
re-arming, because a tower treats the two as one event: a channel exists,
and this message carries the newest set for it. A protocol with two
messages would offer two ways into one state, and it would owe an answer
for the case where the first message received is the re-arming kind.

\texttt{armed} shows the owner the coverage gap between the state the
owner has reached and the state the tower can defend. Without the reply,
the owner can only assume the gap is empty. The reply is an
acknowledgement and not a barrier. An owner need not wait for it, because
a tower bounded at a lower state still punishes, and still pays the
balances of the state its set names.

\texttt{forget} releases the storage for a channel. Without that message,
a tower run by a third party accumulates the sets of closed channels
indefinitely.

\begin{rmk}
A tower must refuse a set bounded at a state below the state it already
holds. Such a set cannot punish a cheat drawn from the states in between,
so accepting it narrows the coverage while resembling an ordinary update.
This rule is the one judgement a tower makes; everywhere else it stores
what it receives.
\end{rmk}

\begin{rmk}
A rented tower needs ownership records as well as admission control, and
the two mechanisms stop different attacks. Admission control is a list of
the parties that may speak to the tower, and it stops a stranger from
filling the tower's disk. An ownership record, kept per channel, stops a
\emph{paying} client from re-arming or discarding another client's
channel. A tower without ownership records would let one client take from
another exactly the protection that other client rented.
\end{rmk}

\subsection{The two deadlines a tower runs against}
\label{wtdeadlines}

A watchtower runs against two deadlines of different lengths. The non-flow
punishment must confirm inside $T$, a window the construction makes
generous. The flow punishment must confirm inside $d_{\text{flow}}$, a window of a
couple of confirmations.

A responsive watchtower protects the flow pot, and any watchtower protects
the non-flow pot. A tower that reacts within minutes defends both pots. A
tower that reacts within hours defends the larger pot and loses the race
for the smaller one. That loss costs the owner at most $F$, and it leaves
the cheater's loss of $A_{BAL}(i)$ in place. Lightning already expects the
same responsiveness from its towers, and expects it over the whole
channel. This construction requires it over a bounded fraction.

No part of this section asks the \emph{owner} to stay online to be
\emph{defended}, and that property is the one worth keeping. A
construction that placed the flow outside the punishable pot would
require an online owner. A defence that cannot be pre-signed against a
fixed outpoint cannot be delegated to a blind watchtower at all. The
subprotocol of section \ref{quit} is the one exception in this paper, and
section \ref{quitwindow} explains why no other arrangement serves it.

\paragraph{The limits of a tower's guarantee for an absent owner.} The guarantee is
a defence against a stale state and nothing wider. A tower holds the
punishment set, which spends the pots to the punisher; it holds no claim
leaf and no preimage, so it cannot collect an HTLC at the current state on
behalf of an absent receiver. An owner who is away while a counterparty
exits honestly keeps the balances \txname{DistributeNonFlow} assigns and
loses any HTLC whose claim leaf goes unexercised before its refund matures.
Collecting those is a separate service, and this paper does not specify
one.

\paragraph{A punishment sweeps the HTLCs without resolving them.}
\txname{PunishAliceFlow($i$)} takes the flow pot whole, which includes the
principal of every HTLC outstanding at $i$. It creates no HTLC output,
reveals no preimage, and preserves no individual expiry. A punisher is
therefore compensated in channel balance without observing a fulfilment,
and the two are different facts for a forwarding node: it holds value and
not the preimage its own incoming channel requires. A forwarder in that
position must fail the incoming HTLC upstream rather than fulfil it, and
must do so with enough depth behind the punishment to be sure it stands.
A complete account of a forwarded obligation across every kind of pot
spend is left to the implementation this paper does not describe.

\section{Recovering from lost state}
\label{quit}

A state indexes every transaction in section \ref{path}, so an owner needs
a state in order to exit. The penalty of section \ref{bounded} covers the
common failure, an owner who holds the wrong state: such an owner asserts
a remembered $j<i$ and loses $f_A(i)+P+D$, where $f_A(i)$ is their flow
share at the state the punishment settles on and $D$ is the balance that
moved between $j$ and the state the channel reached. The owner survives
that failure, and bounding the penalty is part of what makes it
survivable.

\paragraph{The part the construction does not supply.} The penalty is
bounded and $D$ is not: nothing in the graph holds it down. An owner one state behind
loses a state's movement; an owner that restored a month-old copy loses a
month of it. So the construction owes an implementation a condition
rather than a mechanism, and it is this: \emph{an owner must not assert
a state without first asking whatever holds a later one}. Section
\ref{bounded} states the bound an implementation obtains when it also
limits how far the balance may move inside that window.

Two things follow, and an implementation that omits either has the
penalty bound in name only. There must be a copy of the state somewhere
the owner's own failure does not reach, which is what section \ref{wt}'s
tower already is for a different purpose. And the exit must consult it
before it asserts --- a question an exit can afford, because it settles
over $T$ blocks and the asking takes one round trip.

The counterparty is not that copy. It holds a later state and will say
so, but it is also the party choosing the bound, so an owner that
believed it would be taking the word of the only participant who gains
by the answer.

The penalty does not cover an owner who holds no state. That owner cannot
assert, and the graph offers them no unilateral move. They can ask the
counterparty for a cooperative close, and otherwise they wait. The
counterparty can decline for as long as they like, and declining costs the
counterparty nothing.

\paragraph{The meaning of \emph{no state} here.} It does not mean the loss of
every byte. Taking value out of a covenant output needs a signature the
counterparty made, and no seed reproduces that signature. An owner who has
kept nothing can therefore spend nothing by any route: not the exit, not
the quit, not even the first transaction of either chain. Only the
counterparty's cooperation recovers that owner's money, and no mechanism
in this paper changes the fact.

The quit serves the owner who has lost the \emph{per-state} material and
has kept the material that \txname{Setup} fixed. The two kinds of material
differ in how an operator can look after them:

\begin{center}\small
\begin{tabular}{lll}
\toprule
 & changes & how it is kept \\
\midrule
the static set & never & backed up once, offline, and left alone \\
the per-state set & every update & cannot be restored from a backup safely \\
\bottomrule
\end{tabular}
\end{center}

The static set holds \txname{CommitSetup}'s outpoint, \txname{Setup}, the
channel parameters, the counterparty's identity, and the quit chain of
section \ref{quitchain}. An implementation writes that set once. The
operator can copy the static set to cold storage on the day the channel
opens and leave it there.

The per-state set admits no such treatment. Restoring an old copy of it
produces the stale assertion this section exists to handle.
\textbf{An implementation should tell its operator about the difference},
because an operator will otherwise back up both sets on one schedule, and
that schedule endangers the per-state half.

Lightning answers this with
\texttt{option\_}\allowbreak\texttt{data\_}%
\allowbreak\texttt{loss\_}\allowbreak\texttt{protect} \cite{bolts}. The
peer tells the recovering party that it holds a lower state. The
recovering party holds a payout key derived from its seed, so its own
output stays spendable in whatever commitment the peer publishes. Section
\ref{setup} gives this construction the same property at no cost, because
\txname{Setup} fixes each owner's payout address and no state changes it.

Neither mechanism supplies \emph{compulsion}. The peer still chooses
whether to publish anything, and a peer who prefers a lower balance has
every reason to publish nothing.

This section presents a subprotocol that removes that choice. Its
transactions carry no state index, and the owners sign all of them once,
at setup.

\subsection{The quit chain}
\label{quitchain}

The quit consists of three transactions and one clock. Alice broadcasts
\txname{AliceCommitQuit}. That transaction commits Alice to quitting,
starts the clock, and creates one authorisation output per pot. Bob may
answer within $Q$ blocks. For each pot he leaves unsettled, Alice's sweep
of that pot pays her the whole of it. No transaction names a state, and
the owners sign all three once, when the channel opens.

The quit does not tell Alice what she is owed. Alice does not know what
she is owed, and that ignorance is her reason for quitting. The quit makes
\emph{Bob} state the amount. Bob keeps a share of the channel only by
publishing the current state himself. That obligation is the compulsion
that \texttt{option\_}\allowbreak\texttt{data\_}%
\allowbreak\texttt{loss\_}\allowbreak\texttt{protect} omits.

The table gives Alice's chain, and Bob's chain mirrors it.

\begin{center}\small
\begin{tabular}{lll}
\toprule
transaction & inputs & outputs \\
\midrule
\txname{AliceCommitQuit} & \ioname{Alice\_Exit\_out} &
  \ioname{quit\_flow\_out}, \ioname{quit\_nonflow\_out} \\
\txname{AliceQuitsFlow} & \ioname{quit\_flow\_out},
  \ioname{flow\_out} & $F$ to Alice \\
\txname{AliceQuitsNonFlow} & \ioname{quit\_nonflow\_out},
  \ioname{nonflow\_out} & $I_{BAL}-F$ to Alice \\
\bottomrule
\end{tabular}
\end{center}

\paragraph{One sweep per pot.} Each sweep names one pot and the
authorisation output belonging to it. A sweep naming both pots would share
its fate with whichever pot settled first: that spend removes a mandatory
input, and the claim on the other pot becomes unconfirmable with it. An
answerer could then settle the flow pot alone and hold the balance pot
against an owner who has spent their exit root and kept no state to assert
with. Two authorisation outputs keep the two claims independent. One
output moved onto both sweeps would restore the conflict, because spending
it for one pot would retire the claim on the other.

\paragraph{The root the quit chain hangs on.} The quit chain hangs on
\ioname{Alice\_Exit\_out}, the root the exit chain uses. \txname{Setup}
therefore gains no output, and the two chains conflict on their first
input. The shared root states a rule of the construction. An owner quits
because they hold no state to assert with, so the exit chain serves them
no purpose. An owner who has asserted holds a state and needs no quit.

The shared root makes that exclusion a property of the graph. A cheater
cannot assert a stale state and then threaten the pots with a quit. An
owner who has quit cannot assert. Neither case reaches the analysis.

The root keeps its $4\epsilon$. It keeps the distinct
\txname{AliceCommitExit($i$)} signed against it at every state, and all of
those remain mutually exclusive. \txname{AliceCommitQuit} is one further
transaction spending the root, signed once. The root also carries one
additional leaf, which section \ref{quittax} describes, and only a quit
reveals that leaf.

\begin{rmk}
\label{sharedroot}
The shared root depends on the bounded penalty, and a deployment should
treat the two choices as one. The shared root costs the bluff of section
\ref{quitgame}. That bluff needs an owner who can quit and still exit
honestly from the same root, and the shared root denies them both moves. A
bounded penalty makes the loss affordable, because section \ref{bounded}
limits what an answerer forfeits, and the bluff is then a refinement
rather than the mechanism. A deployment that chooses the confiscating form
needs the bluff, and should give the quit a \txname{Setup} output of its
own at $2\epsilon$ per owner.
\end{rmk}

\paragraph{The clock.} Both authorisation outputs sit behind
$\opc{CSEQV}(Q)$, and $Q$ exceeds the dispute window. Section
\ref{quitwindow} sizes $Q$. Each carries a speedup output of its own, as
the exit and punishment roots do. The sweeps commit to the txid of
\txname{AliceCommitQuit}, so a fee bump must accelerate
\txname{AliceCommitQuit} through a child and must not replace it.

\paragraph{The threat.} The two sweeps together pay the whole channel to
Alice, and each pays the whole of one pot. The size of that payment is the
mechanism. It is the largest claim the graph can make against an outpoint
fixed at \txname{Setup}, and it leaves Bob no answer cheaper than the
truth on either pot. The amounts make no claim about what Alice is owed,
and no part of the construction reads them as one.

\paragraph{One consequence of section \ref{setup}.}
\ioname{Alice\_Exit\_out} is an output of \txname{Setup}, and
\txname{Setup} is not on chain. A quitting owner must therefore broadcast
\txname{Setup} first. The static set holds \txname{Setup}, so every owner
able to quit holds it. The extra confirmation falls on a path with no
urgency, because section \ref{quitwindow} sizes $Q$ in weeks.

\subsection{The quit's weight tax}
\label{quittax}

An unpadded quit is the cheapest unilateral close in the construction, and
it is cheapest for the owner who starts it. Alice broadcasts three
transactions and pays $3\epsilon$. Bob answers with four transactions and
pays $4\epsilon$. Bob's distributions pay Alice $A_{BAL}(i)$ on the
timeline her own exit would have taken. Alice pays half the cost for the
same outcome at the same speed. Every owner who wanted out of a channel
would then quit rather than exit, whatever their database held, and the
escape hatch would bypass the one-time signature that the construction
rests on.

The construction therefore charges a quit what an exit costs. The leaf
through which \txname{AliceCommitQuit} spends the root carries a run of
dead bytes: $\opc{OP\_FALSE}$, $\opc{OP\_IF}$, padding, $\opc{OP\_ENDIF}$,
and then the covenant check. No node executes those bytes. Alice must
nevertheless publish them, because a script-path spend reveals its
leaf.

The padding weighs as much as one ordinary transaction, so
\txname{AliceCommitQuit} consumes $2\epsilon$ in place of one. With the
two sweeps the quit consumes $4\epsilon$, which is the whole root.
\txname{Setup} funds that root for an exit of four transactions, and a
quit of three consumes the same amount. Alice spends what Bob spends, the
sweeps carry no change, and \txname{Setup} needs no additional money. The
tax consumes slack the root already carries. The figures of section
\ref{wots} put an ordinary transaction of this graph at some 2,300 weight
units. Dead script sits in a tapscript witness, which weighs one unit per
byte, so the padding runs to about 2,300 bytes.

A pre-signed transaction pays the difference between its inputs and its
outputs, so padding raises no fee. It raises the weight that a fixed fee
must cover, and the allocation at \txname{Setup} answers for it: the
authorisation outputs are smaller by $\epsilon$ than an unpadded spend of
the root would leave them.

An answered quit confirms no sweep, and an authorisation output is then
unspendable, because its sweep names a pot that is already settled. The
$2\epsilon$ resting there is forfeited rather than paid to a miner. A quit
costs its owner the root whether or not the answer comes, which is the
parity this section exists for.

The tax is denominated in weight and not in satoshi, and that choice
carries the argument. The parity between a quit and an exit then holds in
every fee market, and no party maintains it. The length of the padding is
also not a constant an implementer writes down once. It follows from the
one-time-signature verification cost, and $\epsilon$ follows from the same
cost, and the two owners agree that cost when the channel opens. A change
of signature scheme moves both quantities together.

The alternative design compensates Bob directly: his non-flow distribution
pays him a small $P'$ for the fees the quit cost him. That design fixes a
number of satoshi at setup against a fee market nobody can forecast. A
fall in fees turns $P'$ from compensation into a reason to force a close.
A tax denominated in weight tracks the market by construction.

\begin{rmk}
The padding has two requirements.

The padding must sit in the leaf \emph{script} and not in the witness
stack. Bitcoin Core caps every tapscript witness stack item at 80 bytes
and exempts the script from that check. The script is therefore the one
part of a witness with no standardness ceiling below the transaction's own
weight limit.

The sizing of $\epsilon$ must exclude the quit. $\epsilon$ is the fee of
one ordinary transaction, and the padding weighs as much as two ordinary
transactions. An implementer who counts the padded quit as ordinary
triples the weight of the heaviest transaction. $\epsilon$ then triples,
and the padding triples with it, and the recursion has no fixed point. An
implementer sizes $\epsilon$ over the graph without the quit, and computes
the padding from $\epsilon$ afterwards.
\end{rmk}

\begin{figure}[h]
\centering
\begin{tikzpicture}[x=1cm, y=1cm]
\node[setupb, minimum width=112mm, anchor=north west] (su) at (-0.2,0) {Setup};

\node[txout, anchor=north] (aq)  at (1.3,-1.3) {Alice\_Exit\_out\\$4\epsilon$};
\node[floatout, anchor=north] (flo) at (4.9,-1.3) {flow\_out\\$F$};
\node[txout, anchor=north] (nfl) at (7.0,-1.3) {nonflow\_out\\$I_{BAL}-F$};
\node[txout, anchor=north] (bex) at (9.9,-1.3) {Bob\_Exit\_out\\$4\epsilon$};

\node[al, anchor=north] (acq) at (1.3,-2.8) {AliceCommitQuit\\$3\epsilon$: padded};
\node[al, anchor=north] (aqt) at (0.1,-5.6) {AliceQuitsFlow};
\node[al, anchor=north] (aqn) at (2.6,-5.6) {AliceQuitsNonFlow};
\node[txout, anchor=north] (out) at (1.35,-7.0) {the two pots to Alice};

\node[bo, anchor=north] (bco) at (9.9,-2.8) {BobCommitExit($i$)};
\node[bo, anchor=north] (bas) at (9.9,-4.2) {BobAssertExitState($i$)};
\node[bo, anchor=north] (bd)  at (9.9,-5.6) {Bob's two distributions};
\node[txout, anchor=north] (bout) at (9.9,-7.0) {the state $i$ payouts};

\coordinate (bus) at (5.95,0 |- aqt.east);

\draw[fl] (1.3,-0.62) -- (aq.north);
\draw[fl] (4.9,-0.62) -- (flo.north);
\draw[fl] (7.0,-0.62) -- (nfl.north);
\draw[fl] (9.9,-0.62) -- (bex.north);

\draw[fl] (aq.south)  -- (acq.north);
\draw[fl] (acq.south) -- (aqt.north);
\draw[fl] (acq.south) -- (aqn.north);
\draw[fl] (aqt.south) -- (out.north);
\draw[fl] (aqn.south) -- (out.north);
\node[lbl, anchor=west] at (1.45,-4.3) {$\opc{CSEQV}(Q)$};
\node[lbl, anchor=north, text=gray!60] at (1.3,-3.45)
  {or \txname{AliceCommitExit($i$)},\\never both};

\draw[fl] (bex.south) -- (bco.north);
\draw[fl] (bco.south) -- (bas.north);
\draw[fl] (bas.south) -- (bd.north);
\draw[fl] (bd.south)  -- (bout.north);
\node[lbl, anchor=north east, text=gray!60, align=right] at (9.75,-4.85)
  {$\opc{CSEQV}(d_{\text{flow}})$ on one branch\\$\opc{CSEQV}(T)$ on the other};

\draw[bus] (flo.south) -- (4.9,0 |- bus);
\draw[bus] (nfl.south) -- (7.0,0 |- bus);
\draw[bus] (4.9,0 |- bus) -- (7.0,0 |- bus);
\draw[fl]  (4.9,0 |- bus) -- (aqn.east);
\draw[fl]  (7.0,0 |- bus) -- (bd.west);

\node[lbl, anchor=north, text=orange!65!black] at ($(bus)+(0,-0.1)$)
  {one of the two wins};

\node[note, anchor=north west, text width=118mm] at (-0.2,-7.9)
  {Alice has lost her state and cannot assert. She publishes
   \txname{AliceCommitQuit}, which threatens the whole channel after $Q$.
   Bob's only answer is his ordinary exit at the current state, which takes
   the two pots out of reach first. Neither quit transaction is indexed by a
   state: the owners sign both once, at setup. The quit spends the root
   the exit would have used, so Alice takes one route or the other. That
   exclusion states the rule rather than restricting her, because she
   quits only when she holds no state to assert with. If Bob answers, the
   quit dies with its inputs spent.
   \txname{AliceCommitQuit} is padded to $3\epsilon$ so that quitting
   costs Alice what exiting costs Bob; section \ref{quittax} says why it
   must.};
\end{tikzpicture}
\caption{The quit, and the only answer to it. Bob's chain is the chain of
figure \ref{fig:graph}.}
\label{fig:quit}
\end{figure}

Figure \ref{fig:quit} sets the quit beside the answer to it: Alice's
commitment and its two sweeps on one side, Bob's exit on the other, and
the pots between them that each side reaches.

Bob has three courses. If Bob answers with a stale $j$, he reveals his
one-time signature over $j$, and the punishment of section \ref{bounded}
applies. Alice needs \emph{some} retained $k>j$ for it, and not the
current state. If Bob answers honestly, his distributions spend both pots, both sweeps
lose an input, and Alice recovers $A_{BAL}(i)$, having learnt $i$ from the
chain. If Bob settles one pot and leaves the other, he keeps a share of
the pot he settled and Alice sweeps the whole of the one he did not. If
Bob does not answer at all, Alice takes the channel.

\subsection{Sizing the quit window}
\label{quitwindow}

Write $c$ for the number of blocks one transaction may take to confirm
under congestion. The same operational judgement sizes $T$, and the graph
supplies neither quantity. Both clocks start at the broadcast of
\txname{AliceCommitQuit}, because that broadcast is what tells Bob.

\begin{center}\small
\begin{tabular}{ll}
\toprule
 & blocks before the pots are spent \\
\midrule
Alice & $c$, then $Q$ \\
Bob, answering at once, non-flow & $c + c + T + c$ \\
Bob, answering at once, an HTLC claim & $c + c + d + c + c$ \\
\bottomrule
\end{tabular}
\end{center}

A Bob who answers immediately therefore needs $Q$ above
$\max(T+2c,\; d+3c)$. That floor is not the quantity to choose. The
margin above the floor is Bob's allowance: he must notice the quit, be
awake, hold fees and act. The size of that allowance depends on which
parties can act at all.

\paragraph{No watchtower can answer a quit.} Section \ref{wt} shows that
an owner can delegate the punishment in full. \txname{Setup} or the
punishment itself creates every input the punishment spends, so a blind
tower holding no key can run the whole response. The answer to a quit has
a different shape. It is \txname{BobCommitExit($i$)} followed by
\txname{BobAssertExitState($i$)}, and that assertion carries Bob's
one-time signature over $i$.

Bob cannot pre-sign one assertion per state and leave the assertions with
a tower. Two assertions under one one-time key, over different sequence
numbers, are the evidence the punishment consumes. A tower holding the
assertions for $i$ and $i+1$ could punish Bob itself, and section \ref{wt}
grants a tower no trust.

Bob cannot leave the tower his latest assertion alone either. Deletion is
no security boundary, and a tower that received the preceding assertion
already holds everything it needs.

The quit is therefore the single point in this construction at which an
owner must act personally, and the final paragraph of section \ref{wt}
carries that exception. $Q$ must measure a person's reaction time rather
than a tower's. A shorter $Q$ would turn a rare backup failure on Alice's
side into a total loss on Bob's side, with no fault on Bob's part, at a
cost to Alice of one transaction.

\paragraph{The window.} We take
$$Q \;=\; T + 4320,$$
which is a month of blocks above the dispute window. That value clears the
floor for every plausible $c$, because $T+2c$ reaches $T+4320$ only at
$c>2160$.

Two weeks is the outer bound Lightning implementations accept for
\texttt{to\_}\allowbreak\texttt{self\_}\allowbreak\texttt{delay}
\cite{bolts}, and that parameter asks a party for the same thing: act
within the window or lose. The analogy does not hold here. A watchtower
answers \texttt{to\_self\_delay}. No watchtower answers a quit, so $Q$
must measure the reachability of a person rather than the uptime of a
daemon. A person can be away for two weeks.

A generous $Q$ costs almost nothing, so this paper fixes the value rather
than leaving it to a negotiation. In the case the quit exists to produce,
Bob answers, and Alice then recovers at Bob's exit speed, $T+3c$. She
waits for $Q$ only when the counterparty has genuinely gone. An owner
whose counterparty has vanished, and who has lost their own state, has no
reason to hurry. A month in place of a fortnight costs that owner a slower
recovery. A $Q$ too short for Bob costs Bob the whole channel.

\begin{rmk}
\label{quitnuisance}
A quit is not a cheap way to harass a counterparty. The padding of section
\ref{quittax} makes Alice pay the same $4\epsilon$ Bob pays, so a quit is
not the cheap way to force a close. What remains is the ordinary
observation that either party may close a channel unilaterally at their
own expense. The exit permits the same thing, and so does every payment
channel.

Two further points deserve attention. A quit spends Alice's exit root, and
Alice holds one such root, so she cannot quit and then exit honestly. And
no argument here favours a $Q$ that makes answering difficult. A long
window costs the quitter, who chose to quit. A short window costs a
counterparty who did nothing.
\end{rmk}

\subsection{The guarantee a quit gives, and the one it does not}
\label{quitgame}

The quit does not guarantee that Alice recovers $A_{BAL}(i)$. Bob is
tempted to answer with the $j$ that maximises $B_{BAL}(j)$, which is his
own high-water mark rather than the opening state. An Alice who retained
nothing cannot contest such an answer. The guarantee is weaker, and it is
this: Bob cannot answer stale \emph{safely}, because he does not know what
Alice kept.

Let $G=B_{BAL}(j)-B_{BAL}(i)$ be his gain if unpunished, $L$ what the
punishment costs him if he is, and $q$ his belief that Alice holds some
$k>j$. He answers stale when
$$(1-q)\,G \;>\; q\,L, \qquad\text{that is, when } q < \frac{G}{G+L}.$$

The protocol must therefore manage $q$, and that requirement gives Alice a
reason to quit sometimes without having lost anything. An Alice who
invokes the quit only on a genuine loss \emph{announces} the loss by
invoking it. Her $q$ then falls to her retention probability, and Bob
answers stale. Suppose instead that Alice quits whenever she loses state,
an event of probability $\lambda$, and bluffs with probability $p$ when
she has lost nothing. Then $q = p(1-\lambda) / (p(1-\lambda)+\lambda)$,
and that value deters Bob for every $j$ when
$$p \;\geq\; \frac{\lambda}{1-\lambda}\cdot\frac{G}{L}.$$

The bound is only as good as $L$, and section \ref{bounded} keeps $L$
small. A confiscating punishment sets $L$ to Bob's whole balance, and at
$\lambda=1\%$ with $G=L$ a bluff rate of one occasion in a hundred
suffices. A bounded penalty sets $L$ to $f_B(k)+P$, a few hundredths of
the flow ceiling, and the same arithmetic demands a rate in the tens of
per cent. Each bluff costs Alice a channel, because Bob answers by closing
it, so no operator would run that rate.

\paragraph{The quit's guarantee.} The quit guarantees compulsion pot
by pot, and compulsion does not depend on $L$. Bob keeps a share of either
pot only by settling that pot, and a pot he leaves alone passes whole to
Alice when $Q$ expires. Settling one pot buys him no hold over the other,
because the two sweeps of section \ref{quitchain} carry independent
authorisations. Alice does not wait on a counterparty who has decided to
stay silent. The quit does not guarantee \emph{which} state the resolution
lands on. Bob may answer
at a $j$ Alice cannot disprove, and Alice then recovers $A_{BAL}(j)$
rather than $A_{BAL}(i)$.

Bob has one further answer, and it bounds the guarantee from the other
side. Bob may settle at no state at all and quit himself. The two quits
then race, and section \ref{bothquit} gives the race to the owner whose
commitment confirms first. Alice loses nothing to that answer unless Bob
commits within $c$ blocks of her own commitment. A Bob who commits that
fast turns Alice's recovery into a gamble for the channel. Alice's floor
is therefore not $A_{BAL}(j)$ alone. Her floor is $A_{BAL}(j)$ when Bob
settles, and a race that Bob must start almost immediately when he does
not.

Lightning's \texttt{option\_}\allowbreak\texttt{data\_}%
\allowbreak\texttt{loss\_}\allowbreak\texttt{protect} gives a recovering
party roughly the same thing: whatever the peer publishes, plus the
ability to spend the party's own output of it. The quit adds one
obligation. The peer must publish something. A deployment that wants the
stronger guarantee must adopt the confiscating punishment as well, and no
deployment gets both guarantees at once. The punishment supplies the
quit's deterrent, and section \ref{bounded} spends that deterrent on an
outcome it argues is worth more.

One consequence holds under either guarantee, and an implementer can act
on it. Partial retention is nearly as good as complete retention. Bob is
safe only at a $j$ that exceeds every state Alice kept. An owner who
checkpoints occasionally therefore bounds $G$ to the movement since their
most recent checkpoint, and that owner need not hold the current state at
all. A bound on $G$ is worth more here than a bound on $L$, because the
owner chooses it.

The bluff is a refinement and not the mechanism, and section
\ref{quitchain} makes it an expensive refinement. A quit spends the root
the exit would have used, so a bluffer surrenders the honest unilateral
close and keeps the overpaying one. A bluffer whose counterparty answers
loses nothing, because the channel closes in any case. A bluffer whose
counterparty stays silent has one move left: take the whole channel. An
implementation may decline to bluff. An implementation must not read the
rate above as a specification while running a bounded penalty, because at
those values the rate is no specification.

\begin{rmk}
\label{quitequilibrium}
This argument is an equilibrium argument and not a cryptographic one. It
is the one place in the paper where a security property rests on a belief
rather than on a script. The argument is also single-shot, so it
understates the deterrent between identified nodes. One stale answer ends
a routing relationship worth more than one channel's high-water mark. The
graph cannot charge that cost, and the network can.
\end{rmk}

\subsection{Two simultaneous quits}
\label{bothquit}

Two owners who both lose state both quit, and their sweeps then conflict
pot by pot: each owner's flow sweep against the other's, and each non-flow
sweep against the other's. Every relative lock runs from its own
commitment, so the commitment that confirms first matures first. When more
than $c$ blocks separate the two commitments, the leading owner may take
both pots and the trailing sweeps lose their inputs. The pots are taken
separately, so a leading owner who acts on one alone leaves the other to
the trailing sweep.

The construction keeps that race and does not soften it. The obvious
softening is a \txname{BothQuit} that spends both quit outputs and pays
the balances the owners agreed at setup, replacing the race with a fixed
outcome. No lock makes such a transaction work.

Give \txname{BothQuit} the same $\opc{CSEQV}(Q)$ as the single-sided
quits, and the single-sided quit dominates it. An owner who broadcasts
their own quit collects the whole channel if that quit confirms, and
collects the opening balances if it does not. Defecting costs that owner
nothing, so neither owner broadcasts \txname{BothQuit}.

Give \txname{BothQuit} a shorter lock, and it always confirms. It then
hands the opening balances to whichever owner they favour, as an option. A
counterparty who has \emph{not} lost state commits to quit whenever
$B_{BAL}(0) > B_{BAL}(i)$, and collects the difference. That difference is
every payment the quitting owner ever received on the channel, reversed.

The construction therefore has no \txname{BothQuit}. Two owners who have
both lost all state on one channel race for it, and the owner who notices
first wins. That outcome is worse than a negotiated split, and the case is
rarer than the case the quit exists for. Removing the race in the rare
case would give every counterparty an option in the common case.

\subsection{The quit's cost in outputs, leaves and signatures}

The quit adds no output to \txname{Setup}, because it shares the exit
root. It adds one leaf to each of the two exit roots, and that leaf
carries the padding of section \ref{quitchain}. It adds six
transactions: \txname{AliceCommitQuit}, its two sweeps, and the three
mirrors. The owners sign all six once, when the channel opens.

No cost recurs. The quit transactions carry no state index, so the
per-update signature exchange of section \ref{newmsgs} omits them, the
one-time key never covers them, and a watchtower never retains them. The
storage bound of section \ref{wt} therefore holds in both its order and
its constant. The $\epsilon$ a quit spends comes from the exit root, and
the quitting owner has no use for that root as an exit. The fee falls on
the owner who invokes the quit, and on nobody else.

The subprotocol costs the construction one clean statement: that no owner
need ever be online. That property holds for the punishment and fails for
the quit. At $Q = T + 4320$, the quit asks an owner to notice a quit
against one of their channels within a month.

\section{Realising \texorpdfstring{\opc{OT-CSIGV}}{OT-CSIGV}}
\label{wots}

Section \ref{outputs} writes every leaf that proves something about a
state number in the base paper's notation, as \opc{OT-CSIGV} followed by a
comparison. That notation serves an argument about what the scripts
decide. It is a notation and not a specification, and a node cannot
execute it as written.

\subsection{The nibbles the verifier leaves on the altstack}

The base paper's Appendix A defines \opc{OT-CSIGV} as an operation that
verifies the signature and leaves the signed value $M$ on the stack. The
appendix then composes that operation with \opc{CVALV}$(i)$ and with
\tuple{$i$} \opc{LESSTHAN} \opc{VERIFY}. The verifier we build against
does neither of those two things. This section separates the properties of
that verifier from the properties of Bitcoin.

\paragraph{An implementation choice.} The generator we use leaves $M$ on
the \emph{alt}stack rather than on the stack. It also leaves $M$ as
nibbles in reverse order, eight of them for a four-byte state number,
rather than as a number. A caller follows the verifier with one
\opc{OP\_FROMALTSTACK} per element, and combines the elements when it
wants a number. Another generator could combine them itself and present
\opc{OT-CSIGV} as the appendix writes it. Nothing forbids that design. It
performs the same work inside the verifier.

The existence of the work is not an implementation choice. Winternitz
verification runs one hash chain per digit, and Script has no loops, so
every verifier recovers the message digit by digit. Only the combination
of the digits, and the party that performs it, remain open.

\paragraph{A consensus limit.} Combining the digits produces a value that
Bitcoin's arithmetic must accept as an operand, and an operand holds four
bytes. A fragment that hands \opc{LESSTHAN} a recovered 32-bit state
number therefore fails for every number above $2^{31}-1$, whoever writes
the fragment. The failure happens inside the verifier and not at the
comparison. The base paper's sequence-number range carries the same bound,
and the appendix derives neither of the two.

\subsection{Comparing the nibbles instead}

Neither consumer of $M$ needs the number. \opc{CVALV}$(i)$ asks whether
$M$ equals $i$, and the punishment asks whether $M$ falls below $i$. The
nibbles answer both questions as they arrive.

\paragraph{Equality needs no comparison.} The leaf contains $i$, so the
message is fixed when the owners build the script, and the script recovers
nothing. Write $W$ for the Winternitz parameter and $d_k$ for the $k$-th
digit of the signed message. A public key element satisfies $pk_k =
\mathcal{H}^{(W-d_k)}(sig_k)$. For known digits, the script hashes each
signature element a fixed number of times and compares the result against
$pk_k$, which it carries inline. The witness holds bare preimages and no
digits. The pair \opc{OT-CSIGV}$(K)$ \opc{CVALV}$(i)$ collapses into one
check: a signature over $i$ exists.

\paragraph{Ordering needs one comparison, inside a limb.} The punishment
does not know the signed value in advance, so the script must recover it.
Write \emph{limb} for a run of recovered nibbles folded into one Script
operand. Two 16-bit limbs compared lexicographically answer the same
question as the two whole numbers, because both values have the same fixed width. No limb
approaches the four-byte ceiling, so this comparison is correct over the
whole 32-bit range. The $2^{31}$ limit a single recovered operand would
carry is not a limit on it. The generated vectors exercise it at $2^{31}$ and at
$2^{32}-1$.

\subsection{The measured cost of the two predicates}

We measured the implementation described here against a stock node. The
measurement used a key of the width a state number needs, and a real
signature rather than an assumed witness.

\begin{center}
\begin{tabular}{lrrr}
\toprule
 & script & witness & total \\
\midrule
\opc{OT-CSIGV}$(K)$ \opc{CVALV}$(i)$, message fixed & 362 B & 231 B & \textbf{593 wu} \\
\opc{OT-CSIGV}$(K)$ \tuple{$i$} \opc{LESSTHAN}, on limbs & 915 B & 251 B & 1,166 wu \\
\midrule
the base paper's estimate, §2.8.4 & & & 800 wu \\
\bottomrule
\end{tabular}
\end{center}

\paragraph{The fixed-message check is not one length.} It hashes each
signature element $W-d_k$ times, so a message of small digits emits more
opcodes than one of large digits. The figure above is the length at one
sequence number. Over the seven boundary values --- zero, one,
$2^{16}-1$, $2^{16}$, $2^{31}-1$, $2^{31}$ and $2^{32}-1$ --- the check
runs from 287 to 392 bytes, a spread of 105. The longest belongs to the
smallest digits, and the two numbers whose digits are all $\mathrm{F}$
give the shortest.

An implementation that budgeted the figure above as a maximum would be
30 bytes short at the worst of those. The generated vectors carry every
one.

Two of the seven never reach a script, though this comparison could take
them. The construction refuses to sign a sequence number above $2^{31}-1$.
That bound is a rule the construction imposes on itself and not one Bitcoin
imposes on the limb comparison. Its reason is the four-byte operand: any
fragment that assembles the digits into a single operand --- which is how
the base paper writes the check, and how another generator may well build it
--- inverts $j<i$ above $2^{31}-1$ and reads a stale assertion as fresh.
Holding every sequence number below that bound means no such fragment can be
substituted and silently invert the punishment. The cost is the span of a
channel: $2^{31}-1$ states, or 6.8 years at ten updates a second, rather
than the 13.6 years the width allows. A channel that reaches it must be closed.

Both figures are the weight a leaf and its witness contribute, and not
the weight of a transaction. They exclude the control block, the rest of
the input, the outputs and the base transaction, so a transaction carrying
one of these leaves weighs more than the figure says. The comparison with
the base paper's estimate is a comparison of the same fragment, which is
what that estimate also measures.

The equality form governs the forwarding budget, because it sits in the
\ioname{XCommitExit\_out} leaf of every exit. That form costs a third less
than the estimate. The ordering form costs 46\% more.

The ordering form appears only in the punishment, and the punishment
races both clocks. \txname{PunishWithOtsSig} carries that leaf, and
section \ref{race} requires it confirmed before the cheater's
\txname{DistributeFlow} --- inside $d_{\text{flow}}$ --- while section
\ref{wtsplit} counts it among the three confirmations that size $T$. A
larger witness there raises the feerate a defender must pay under a
deadline, on the shorter of the two clocks. The cost is charged to a
transaction that is published only when somebody cheats, which is a
different thing from a transaction that is not under a deadline.

\subsection{The encoding is part of the specification}

The order in which a state number's nibbles are signed is a protocol
requirement and not an implementation detail, and getting it wrong fails
silently.

The nibbles come off the altstack in reverse, so a script that folds them
reads the message nibble-reversed. An implementation that signed the state
number's own big-endian bytes would make the leaf compare a
\emph{scrambled} value against $i$. That value is larger than the true one
for some numbers and smaller for others. A stale state can then read as
fresh: the signature verifies, the script runs to completion, and no node
reports an error.

The behaviour of the verifier therefore fixes the encoding of a state
number into the signed message, and the specification must record that
encoding beside the leaves. The specification must record the witness
order too, which runs opposite to the digit order the script checks.

\subsection{The base paper's appendix as meaning rather than script}

The base paper's Appendix A gives the \emph{meaning} of these leaves and
not their text. A reader who implements the appendix as written produces
four unspendable outputs, one for each leaf that uses \opc{OT-CSIGV}. Each
such output looks correct and commits into a Taproot tree correctly. A
reader cannot see that class of error on paper, and a node reports it at
once. Our node reported this error and two others of the same shape, and
the implementation's notes record all three.

\section{Costs and limitations}
\label{open}

\subsection{The flow race}
\label{p1}

Every exit pays $d_{\text{flow}}$, because the branch cannot distinguish
an honest exit from a dishonest one. A refund that lands near its absolute
expiry pays $d_{\text{refund}}$ after it, by section \ref{stale}. Those two short locks are the construction's recurring cost in the
forwarding budget: section \ref{race} sizes $d_{\text{flow}}$ against a
race, and section \ref{stale} sizes $d_{\text{refund}}$ against a
confirmation.

The penalty $P$ supplies the deterrence here. A cheater pays $P$ whatever
their balance, so the condition $P>rF$ never mentions the balance. A
confiscating punishment cannot state such a condition, because it puts the
cheater's own balance at risk. Under confiscation, an owner whose balance
has fallen below the flow ceiling falls outside the condition, and a stale
assertion is a bet worth making for that owner.

The remaining question is the size of $P$, and the factor $r$ carries the
argument. A cheater wins the flow race only by beating a watchtower over
$d_{\text{flow}}$ blocks, and the cheater announces the attempt by confirming an
assertion. $r$ is therefore small against any victim who watches the chain
at all. $F$ is already a hundredth of a large channel. A $P$ of a few
hundredths of $F$ clears the condition, so a penalty far below the
cheater's balance deters the cheat.

One limit remains, and other constructions share it. $P$ deters only an
owner who holds $P$ to lose. Where $A_{BAL}(i)<P$, the trimming rule
applies and the punishment takes what the balance holds. That outcome
deters a party with nothing at stake no better than any other construction
deters them.

\subsection{Transactions, confirmations and immobilised capital}

\paragraph{Five punishment transactions where an OTS-PC channel needs two},
and two more $\epsilon$ on each root. A watchtower's storage stays $\bigO(1)$, because
each set replaces the preceding one. The per-state message grows.

\paragraph{One more confirmation in the budget} than a construction that
gave the flow a chain of its own. The flow descends from the assertion, so
it inherits \txname{CommitExit} and \txname{AssertExitState}. The
construction pays that confirmation for a single property: one assertion
dates both pots of the chain it heads, so one proof of staleness covers
both, and an owner cannot assert one state for the flow and another for
the balances. Section \ref{double} says what the shared date does not
buy, which is agreement between the two owners' chains.

\paragraph{One confirmation in front of every unilateral exit}, because
\txname{Setup} must reach the chain before any descendant of it can.
Section \ref{budget} charges that confirmation to $\Delta$, where it is
the difference between 110 blocks and 122. \txname{Setup} can also stick at
the head of the chain. Every other transaction waits on it, so an owner
under deadline accelerates \txname{Setup} first. The speedup handle is
\txname{CommitSetup}'s change output, which the funder owns outright, so
the machinery exists. The dependency on \txname{Setup} nevertheless
remains a cost.

Package relay could let \txname{Setup} and \txname{CommitExit} confirm
together and return the confirmation \cite{bip431}. That possibility
deserves examination rather than assumption. The topology restrictions
admit one child, and the punishment descends from \txname{Setup} as
well.

\paragraph{Immobilised capital.} This cost has no remedy. Lightning's
in-flight limit is a number that software checks. It constrains behaviour
and immobilises no money. Here the ceiling is $F$ satoshis held at a
\txname{Setup} output for the whole life of the channel, whether or not
any payment is in flight.

\subsection{Sizing \texorpdfstring{$F$}{F}}
\label{p3}

$F$ bounds three quantities at once: the in-flight capacity, the capital
immobilised to provide that capacity, and the amount a cheater who wins
the flow race takes. It does not bound what a channel carries. Section
\ref{ledger} returns an HTLC's principal to its offerer at every
settlement, so an owner's sending is bounded by its balance and the
ceiling is a ceiling on one moment.

It does bound the largest single HTLC an owner may offer without first
rebalancing, and halves of $F$ bound it when the unused flow is divided
evenly. An operator who sizes $F$ at twice the largest HTLC it expects
never meets that case.

Lightning sizes the in-flight quantity too, and the comparison is
instructive.

Section \ref{setup} introduces the Lightning field:
\texttt{max\_}\allowbreak\texttt{htlc\_}%
\allowbreak\texttt{value\_}\allowbreak\texttt{in\_}\allowbreak\texttt{flight\_}%
\allowbreak\texttt{msat}, negotiated in \texttt{open\_channel} and
\texttt{accept\_channel} \cite{bolts}. Each side announces the limit it
imposes on the other, and the value holds for the life of the channel,
because no message renegotiates it. Two such limits bound two quantities
rather than their sum, so they would not serve a shared ceiling; section
\ref{ledger} says what does. The implementations disagree widely
about the default:

\begin{center}
\begin{tabular}{lll}
\toprule
implementation & default & shape \\
\midrule
Core Lightning \cite{cln_maxinflight} & \texttt{UINT64\_MAX} & no limit \\
lnd \cite{lnd_maxinflight} & capacity $-\,1\%$ & proportional, $\approx$ none \\
eclair \cite{eclair_maxinflight} & $\min(50\text{ mBTC},\ 45\%)$ & absolute above
  $0.11$ BTC \\
LDK \cite{ldk_maxinflight} & $10\%$, inbound only & proportional \\
\bottomrule
\end{tabular}
\end{center}

What the spread shows is that the parameter is not determined by the
protocol. The value in flight is the part of the channel whose on-chain
resolution is adversarial and deadline-bound, so the parameter bounds the
cost of one force-close --- and a default is a choice made for a
distribution of users rather than a derivation. The table records the
defaults and not the reasoning behind them, which these projects have not
published in a form this paper can cite.

Two shapes are present, and the difference between them is what matters
for $F$. A proportional cap scales with the channel and bounds a fraction
of it. An absolute cap bounds a quantity of bitcoin, so the fraction it
represents falls as the channel grows.

The eclair default is the instructive one here, because it is absolute.
The $50$ mBTC term binds for every channel above $0.11$ BTC, so on a $5$
BTC channel the effective ceiling is $1\%$ of capacity, which is stricter
than LDK's proportional $10\%$. The same crossing happens for any
absolute cap on a channel large enough.

The same rule suits $F$, because all three quantities $F$ bounds call for
a small value. At $F = 50$ mBTC on a $5$ BTC channel, each of the three is
a hundredth of the channel. An owner's balance falls below $F$ only after
they route away ninety-nine hundredths of what they put in. The
construction therefore suits large channels and serves small ones poorly,
because on a small channel $F$ cannot be both a useful payment size and a
small fraction of the balance. That statement delimits the construction's
applicability more sharply than a percentage rule would.

\section{Related work}
\label{related}

\subsection{Daric collapses the punishment into one floating transaction
that takes the whole channel}
\label{reldaric}

Daric \cite{daric} pairs a punishment with a constant store at both the
parties and the watchtower, which is the pairing this construction also
claims. It reaches that pairing by the route eltoo opened. Its
revocation transactions are floating: signed with
\texttt{SIGHASH\_}\allowbreak\texttt{ANYPREVOUT} \cite{bip118}, they meet
the output condition of every commit transaction the counterparty holds, so
a party keeps only the latest one. The construction is proved in the
universal composability framework, which this paper does not attempt for
its own.

The fixed payout is what makes that collapse possible, and Daric says so in
its own diagnosis of Lightning. A Lightning revocation transaction cannot
be replaced by the latest one because ``the monetary value of each
revocation transaction typically differs from one state to another'' and
the number of them differs too. Daric removes both differences by sending
the channel funds to one joint output and splitting them in a later
transaction, so that each party stores ``a single revocation transaction
with fixed monetary value'' per state. The value it fixes is the whole
channel: a revocation transaction ``gives all the channel funds to'' the
punisher.

So Daric confiscates, and the flexibility it claims is in the floor rather
than in the ceiling. Its deterrent argument rests on the channel reserve, a
minimum balance each party must hold, which deployed Lightning sets at one
per cent of capacity. Raising that reserve raises what a cheater is certain
to lose. What it does not do is leave a cheater holding anything, so the
owner of section \ref{bounded} --- the one whose database rolled back, who
asserts a state they believe to be current --- loses their deposit under
Daric exactly as they do under Poon-Dryja. A chosen $P$ addresses that
owner, and the two designs are not in competition over it: Daric is
answering the deterrence question, and section \ref{bounded} is answering
the question of what an operational failure should cost.

The two mechanisms also resist being combined, for the reason Daric's own
diagnosis gives. A payout that settles the balances at the punisher's state
names amounts that belong to that state, which is precisely the per-state
variation a floating transaction cannot carry. This construction can name
them because the punishment is pre-signed against an outpoint
\txname{Setup} fixes, and because the staleness proof sits in a separate
transaction from the payout: the leaf speaks about $j$ and the outputs
speak about $i$, as section \ref{bounded} puts it. The price is a soft fork
on Daric's side and a one-time signature on this one.

Daric carries the coupling this paper removes. Its commit transaction pays
a joint output that its split transaction spends after $T$ rounds, and
Daric places HTLC outputs on that split transaction. An HTLC output is
therefore created only once the dispute window has run, which is the
ancestry section \ref{budget} measures and section \ref{construction}
rearranges. Daric derives no forwarding delta and makes no claim about one,
so the comparison is structural rather than numerical.

\subsection{eltoo supersedes a stale state instead of penalising it}
\label{releltoo}

eltoo \cite{eltoo} answers the same question this construction answers and
reaches the opposite end of the interval section \ref{bounded} describes.
Its update transactions are rebindable, so a later update can be bound
either onto the setup output, doublespending a stale update, or onto that
stale update's own output, doublespending the settlement beneath it. A
relative lock in the update's output script is what makes the later one
win: the paper's safety argument rests on the victim reacting inside that
lock, and on the reaction confirming within it.

What a cheater forfeits under that rule is the fee and nothing else. The
victim ``can enforce the latest state regardless, by adding fees to her
update'', and eltoo describes the loss to the attacker as the fees paid on
the intermediate update, which are not returned. The channel balance is
untouched. That is the $P=0$ end of the interval, and it is eltoo's own
account of the deterrent rather than an inference from the mechanism.

The rebinding is bought with a consensus change. eltoo specifies
\texttt{SIGHASH\_}\allowbreak\texttt{NOINPUT} and carries a draft BIP for
it as an appendix; \texttt{SIGHASH\_}\allowbreak\texttt{ANYPREVOUT}
\cite{bip118} is the later form of the same flag. The change buys a second
property besides supersession. Each party stores only the latest pair of
update and settlement transactions, because that pair rebinds onto any
intermediate update, and the stored material is the same on both sides.
eltoo names the alternative it avoids: information whose disclosure would
let the counterparty take the funds, which it calls \emph{toxic}. OTS-PC
reaches a constant store by a different route and under no consensus
change, and it keeps the asymmetry eltoo eliminates. By section
\ref{newmsgs} each owner receives signatures on its own transactions and on
none of the counterparty's, and each set replaces the one before it.

eltoo's relative lock carries the tension this paper's $T$ carries, and
the paper states it plainly: a longer timeout defends a participant who is
offline for longer, and ``also mean[s] longer waiting time to retrieve its
own funds in case the other participant stops cooperating''. What eltoo
does not examine is where that lock sits relative to an HTLC. HTLCs appear
in it only as possible contents of a settlement output, and the paper
derives no forwarding budget, so the coupling section \ref{budget} measures has
no counterpart in eltoo to measure against. Watchtowers are likewise absent
from it. The safety argument allows a victim to outsource its reaction to a
third party and does not say what such a party would hold or learn, which
is the subject of section \ref{wt}.

\subsection{Cerberus buys a tower's diligence with collateral and the
channel's privacy}
\label{relcerberus}

Cerberus \cite{cerberus} makes a tower answerable for inaction, which the
graph of section \ref{wtreward} does not. A Cerberus tower locks collateral
on chain in a transaction of its own, and the party that hired it claims
that collateral within a penalty period if the tower fails to dispute a
stale state. The penalty period is longer than the revocation period, which
is what lets the hiring party stay offline across it. The reward runs the
other way and arrives on every update, paid off chain through a one-way
channel; the paper leaves an on-chain form of it to future work.

The collateral is sized against bribery, and that sizing is its cost. It
must be ``at least greater than the total funds locked in the channel by
both parties'', since a counterparty that could outbid it would buy the
tower's silence. A tower therefore immobilises more capital than the
channel it guards holds, per channel, and employing several towers to
survive one crashing multiplies the on-chain transactions by their number.
Section \ref{wtreward} spends nothing on either count: the tower locks no
capital, and its reward is bounded by $\epsilon$ out of the punisher's own
share of the flow pot. What that reward does not buy is the thing Cerberus
collateral does buy. It prices the act of publishing, so a tower here
forfeits nothing by never acting.

The two constructions also sit at opposite corners on what the tower sees.
Cerberus states the position plainly: it ``do[es] not guarantee privacy
from the watchtowers'', and a Cerberus tower is ``aware of all transactions
executed in the channel''. Section \ref{wtprivacy} withholds one
transaction, \txname{WTX-SplitNonFlow($i$)}, and that omission is what keeps
the balances from the tower across every update. The orderings are
therefore reversed. Cerberus buys diligence and pays in privacy and
capital, and this construction keeps the balances private at a reward that
can only price publication.

On the availability a tower cannot be made to sell, Cerberus and this
construction agree. Cerberus concludes that ``at best we can alleviate the availability assumption, but
not abolish it completely'', and section \ref{wtreward} reaches the same
place by a different route: a channel nobody cheats on owes the tower
nothing the graph can enforce, however long the tower watched. Neither
design prices watching, and both price acting.

\subsection{FPPW measures what a tower's collateral costs in coverage}
\label{relfppw}

FPPW \cite{fppw} supplies the two measurements that place the tower of
section \ref{wt} against the collateral designs, and it needs no change to
Bitcoin Script to do so. Its \emph{coverage} is the capacity a tower can
watch as a fraction of that capacity plus the collateral it must lock to
watch it, so a tower that locks nothing covers everything and a tower that
locks as much as it guards covers half. Its \emph{fairness} towards the
client is the share of its balance the client keeps when the tower fails to
respond.

Collateral buys the fairness and spends the coverage. FPPW puts Cerberus
and PISA at a third, because a tower hired by both parties of a channel
must lock twice that channel's capacity, and at full fairness, because the
collateral makes the client whole. FPPW itself reaches a half at the same
fairness, and adds what it shows Cerberus lacks: channel balance privacy.

The tower of section \ref{wt} sits at the far end of both scales. It locks
nothing, so its coverage is one and its own capital places no ceiling on
the capacity it can watch. It also leaves its client no recourse when it
fails to act, so its fairness is zero, and section \ref{wtdeadlines} states
that limit in its own terms. FPPW's table
puts Monitor, DCWC and Outpost in the same corner, which is the honest
placement: the reward of section \ref{wtreward} prices publication, as
their fees do, and buys no guarantee that the tower will earn it. What this
construction adds to that corner is balance privacy at an on-chain reward
the tower can inspect before it agrees to watch.

\subsection{Outpost reads the punishment off the cheater's own transaction}
\label{reloutpost}

Outpost \cite{outpost} shrinks what a tower stores by moving the punishment
onto the chain, which is the move this construction makes for the staleness
proof. A classic Lightning tower holds a signed justice transaction per
revoked state, some three hundred bytes of it. Outpost encrypts that
justice transaction and embeds it in the commitment transaction itself, so
the tower keeps only a sixteen-byte prefix of the commitment's identifier
and a decryption key. A cheater that publishes the commitment publishes the
weapon against itself, and the tower extracts and decrypts it from the
block.

The parallel to section \ref{outputs} is exact in its shape and different
in what it moves. There the leaf of \ioname{XCommitExit\_out} forces the
publisher of an assertion to put a one-time signature over $i$ into a
witness on chain, so the staleness proof is produced by the party being
proved stale. Outpost moves the remedy; this construction moves the proof.
The storage consequences differ accordingly. Outpost's tower still holds
one row per update, smaller rather than fewer, and the paper optimises the
keys with a hash chain. The tower of section \ref{wtsplit} holds one set
and replaces it, because the punishment admits every $j$ below its bound.

Outpost also answers a question section \ref{wtreward} leaves open: how a
tower paid per update can be held to having done the work. Its tower builds
a Merkle tree over the rows a channel has sent it, commits the root in an
\opc{OP\_RETURN} output in the next block, and answers a challenge with a
Merkle proof for a named row. That demonstrates possession of the data and
presence at a recent block, which is what makes paying per update
reasonable. The reward of section \ref{wtreward} buys no such assurance,
and no output in that graph can price availability.

Outpost's tower learns less about the channel than this one does. It sees a
stream of pairs with no channel identifier, so it cannot say which channel
a row belongs to or how many updates a channel has had. Section
\ref{wtprivacy}'s tower is told neither balance, and does learn the
in-flight ceiling, the dispute timeout and the bound its set is signed at.

\subsection{Recovery from lost state in deployed Lightning}
\label{relrecovery}

Deployed Lightning carries two mechanisms for an owner that has lost its
record of the channel, and neither obtains the current state without the
counterparty's cooperation. Section \ref{quit} states what the quit chain
adds to them, and this section states what they are.

lnd's static channel backup keeps the material that \txname{Setup} fixes
and nothing that moves. The backup is taken when the channel opens and
encrypted under the node's seed, and lnd calls it static because one copy
serves for the life of the channel \cite{lnd_recovery}. What it recovers is
bounded to match: ``funds that are in the base commitment outputs, and not
HTLCs''. The recovery is also the counterparty's move rather than the
owner's, since ``the remote peer will discover that we've lost data, and
then immediately force close their channel''. A manual force close exists
for a peer that never reconnects, and the documentation reserves it for the
case where every other route is exhausted.

lnd divides the material the way section \ref{quit} does, into a set that
never changes and a set that changes at every update, and reaches the same
conclusion about which of them a backup may hold. lnd states the hazard of
restoring the changing half directly: a
channel updated since the backup was taken may draw ``a penalty
transaction, seizing all funds'' \cite{lnd_recovery}. An operator who
treats the per-state record as backup-able loses the deposit, and the
design that charges them is the confiscating punishment of section
\ref{bounded}. The penalty $P$ exists for that owner.

BOLT 1's peer storage addresses the changing half by handing it to the
counterparty. A node sends \texttt{peer\_}\allowbreak\texttt{storage} with
an encrypted blob of at most $65{,}531$ bytes, and a peer that offered
\texttt{option\_}\allowbreak\texttt{provide\_}\allowbreak\texttt{storage}
returns the last blob it holds at the next reconnection
\cite{bolt1_peerstorage}. The specification is explicit that the copy may
be behind: ``nodes should not expect their peers to always have their
latest data available''. A node handed an outdated blob may send a warning,
and the specification attaches no further consequence.

Both baselines therefore end at the counterparty's choice, and that is the
comparison section \ref{quit} is making. A silent counterparty publishes
nothing, and a counterparty that answers selectively returns the copy that
suits it. The quit chain replaces the choice with a deadline on each pot
separately: its transactions carry no state index, the owners sign them at
setup, and a pot the counterparty leaves unsettled passes whole to the
owner. What it does not replace is the loss of the static set itself.
Section \ref{quit} states that limit, and lnd's backup is the mechanism
that addresses it.

\section{Conclusion}

OTS-PC couples the dispute window to the forwarding budget. The coupling
follows from the proof the construction uses: a pre-signed transaction
rather than a bearer secret establishes that a higher state exists. No
transaction can move value out of the punishable pot until the dispute
settles, so the HTLC outputs sit behind the window.

Twin-Track Channels break that coupling and keep the reasoning behind it.
The construction splits the pot in two at \txname{Setup}, where the
outpoints are fixed. It gives the asserting transaction one branch per
pot, and puts a short relative lock on one branch and the dispute window
on the other. It splits the punishment to match, so one transaction proves
staleness and a separate transaction reaches each pot. The HTLC outputs
become spendable a few blocks after the assertion, and $T$ leaves the
advertised delta.

Three properties follow from that shape. Both of an owner's distributions
descend from that owner's one assertion, so a chain settles both pots at a
single state, and the amounts in one pot need no reconciliation against
the other. The assertion spends neither
pot, so no chain dies at its assertion, and the signature exchange runs
one way. The two punishments are independent, so a lost race for one pot
does not block the other, and that independence is what makes the short
lock on the flow branch affordable.

Remark \ref{whyots} states what the construction declines to give up. A
revocation secret held by the victim would defend a pot more simply, and
it would anchor the punishment to an outpoint the cheater creates. A blind
watchtower cannot pre-sign against such an outpoint. The one-time
signature moves the staleness proof from a secret the victim keeps to a
signature the cheater publishes. A variant that drops the one-time
signature for part of the channel drops the reason to use OTS-PC for that
part.

One question is a matter of sizing rather than structure. $F$ bounds the
in-flight capacity, the capital immobilised to provide it, and the amount
a cheater who wins the flow race takes. All three call for a small $F$. An
absolute ceiling of the kind eclair uses puts all three at a hundredth of
a large channel. The construction therefore suits large channels and does
not suit small ones.

The split punishment yields a second result beyond the forwarding budget.
The punishment proves staleness in one transaction and takes a pot in
another, so the payout becomes a free choice. The balances can settle at
the punisher's state with a penalty transferred rather than the whole
balance confiscated. The failure that choice addresses is a database that
has silently rolled back, and not theft. Every confiscating design treats
the two alike. The choice costs a fifth transaction on the non-flow dispute
chain. That same transaction lets a watchtower defend a channel without
learning the balances. The choice also costs a quit subprotocol, and the
deterrence of that subprotocol rests on compulsion rather than on a
number.

No formal analysis covers this construction, and a construction that holds
funds deserves one before anybody trusts it. We have built the transaction
graph and checked its structural properties against an implementation. The
implementation exposed several errors in the construction, and such
checking is not a substitute for a proof.

\section*{Note on authorship}

This paper was written with the assistance of Claude Opus 5 (Anthropic). The
model drafted the text and the figures, carried out parts of the analysis,
and reviewed the construction for errors. That exchange produced several
of the design decisions recorded here, and it exposed several errors. The
author reviewed and edited the result, and the author is responsible for
it.

\bibliographystyle{IEEEtran}
\bibliography{references}

\end{document}